\PassOptionsToPackage{dvipdfmx}{graphicx}
\PassOptionsToPackage{dvipdfmx}{xcolor}
\PassOptionsToPackage{dvipdfmx,hypertexnames=false}{hyperref}
\documentclass[12pt,fleqn]{iopjournal}
\usepackage{newtxtext}
\usepackage{cite}
\usepackage{amsmath,amsthm,mathtools,amssymb}
\usepackage[scr=boondox]{mathalpha}
\DeclareGraphicsExtensions{.eps,.pdf,.png,.jpg,.jpeg}
\usepackage{tikz}
\usetikzlibrary{arrows.meta,bending,positioning,calc}

\newcommand{\rmd}{\mathrm{d}}

\hypersetup{
 colorlinks=true,
 linkcolor=blue,
 citecolor=blue,
 pdftitle={Integrable full discretization of the Camassa--Holm equation},
 pdfauthor={Yuta Tanaka, Ken-ichi Maruno, Yasuhiro Ohta},
 pdfkeywords={Camassa--Holm equation, integrable discretization, Casorati determinant, discrete reciprocal (hodograph) transformation, self-adaptive moving mesh}
}

\makeatletter
  \renewcommand{\theequation}
  {\arabic{section}.\arabic{equation}}
  \@addtoreset{equation}{section}

\makeatother

\theoremstyle{plain}
\newtheorem{theorem}{Theorem}[section]
\newtheorem{lemma}[theorem]{Lemma}
\newtheorem{proposition}[theorem]{Proposition}

\theoremstyle{definition}

\theoremstyle{remark}
\newtheorem{remark}[theorem]{Remark}

\begin{document}

\articletype{Paper}

\title{Integrable full discretization of the Camassa--Holm equation}

\author{Yuta Tanaka\textsuperscript{1}, Ken-ichi Maruno\textsuperscript{2}
and Yasuhiro Ohta\textsuperscript{3}}

\affil{\textsuperscript{1}Department of Pure and Applied Mathematics, School of
Fundamental Science and Engineering, Waseda University, 3-4-1 Okubo,
Shinjuku-ku, Tokyo 169-8555, Japan\\
\textsuperscript{2}Faculty of Science
and Engineering, Waseda University, 3-4-1 Okubo, Shinjuku-ku, Tokyo
169-8555, Japan\\
\textsuperscript{3}Department of Mathematics, Kobe University, 1-1
Rokkodai-cho, Nada-ku, Kobe 657-8501, Japan}

\email{tanayu@suou.waseda.jp, kmaruno@waseda.jp,
ohta@math.kobe-u.ac.jp}

\begin{abstract}
We construct an integrable fully discrete Camassa--Holm (CH) system with a
self-adaptive moving mesh for nonzero linear dispersion.  The system is
obtained by reduction from the fully discrete two-dimensional Toda lattice
hierarchy, with time evolution given by composing a Miwa shift with the inverse of
the Miwa shift with the opposite parameter.  Its Casorati determinant tau functions give explicit
\(N\)-soliton solutions, and the bilinear equations follow from a
Pl\"ucker relation and Laplace expansion.  A discrete reciprocal (hodograph)
transformation gives equations for the mesh intervals and the dependent
variable.  For generic parameter values, these equations are locally
equivalent to the quotient form of the bilinear system when supplemented
by a finite nonzero common root of two quadratic equations and a
compatibility condition
on neighbouring cells. The time-continuum limit yields the
self-adaptive semi-discrete CH system, and the subsequent spatial limit
recovers the CH equation.  
\end{abstract}

\keywords{Camassa--Holm equation, integrable
discretization, Casorati determinant, discrete reciprocal
(hodograph) transformation, self-adaptive moving mesh}

\section{Introduction}
\label{sec:intro}

The Camassa--Holm (CH) equation reads
\begin{equation}
 w_t+2\kappa^2w_x-w_{txx}+3ww_x
 =2w_xw_{xx}+ww_{xxx}.
 \label{eq:CH}
\end{equation}
Here \(x\) and \(t\) are the physical space and time variables,
\(w\) is the dependent variable, and \(\kappa\) is a constant.  Equation
\eqref{eq:CH} was first obtained by Fuchssteiner and Fokas
\cite{FuchssteinerFokas} as a bi-Hamiltonian equation.  Camassa and Holm
\cite{CamassaHolm,CamassaHolmHyman} later derived it as a model for
shallow-water waves.  For \(\kappa=0\), it admits peaked solitary waves
(peakons).

We assume \(\kappa\neq0\) and use the following reciprocal (hodograph)
transformation.  Let
\(m=w-w_{xx}\).  Then equation \eqref{eq:CH} takes the transport
form
\begin{equation}
 (\partial_t+w\partial_x)(\kappa^2+m)
 =-2w_x\,(\kappa^2+m).
 \label{eq:CH-transport}
\end{equation}
Define the density by
\begin{equation}
 \rho=\sqrt{1+\frac{m}{\kappa^2}}.
 \label{eq:CH-density}
\end{equation}
This density satisfies the
conservation law \(\rho_t+(\rho w)_x=0\).  Thus the one-form
\(\rho\,\rmd x-\rho w\,\rmd t\) is closed and defines new coordinates
\((X,T)\) through
\begin{equation}
 \rmd X=\rho\,\rmd x-\rho w\,\rmd t,\qquad t=T.
 \label{eq:CH-reciprocal}
\end{equation}
Wherever the map \(X\mapsto x(X,T)\) is locally invertible, the physical
coordinate becomes a dependent field satisfying
\begin{equation}
 x_X=\frac1{\rho},
 \qquad
 x_T=w.
 \label{eq:CH-reciprocal-inverse}
\end{equation}
Here \(\partial_T\) is the time derivative at fixed \(X\).  The two
relations are compatible, since \((x_X)_T=w_X\).  Transformations
of this type relate the CH hierarchy to the Korteweg--de~Vries (KdV)
hierarchy \cite{Fuchssteiner,Hone,Lenells}.  The inverse coordinate
transformation becomes singular where \(x_X=0\).  Such points produce the cusps of
cuspon solutions.

Parker \cite{ParkerCH} obtained a bilinear form of the CH equation in the
reciprocal variables, and Matsuno \cite{MatsunoCH} gave a parametric
representation of its multisoliton solutions.  Here we use the determinant
formulation of \cite{OhtaMarunoFeng}.  Set \(c=1/\kappa^2\).  Under the
dependent-variable transformation
\begin{equation}
 w=\bigl(\log(g/h)\bigr)_T,
 \qquad
 x=X+\log(g/h),
 \label{eq:CH-bilinear-transform}
\end{equation}
the CH equation in the variables \((X,T)\) admits the bilinear
representation
\begin{align}
 &\bigl(c\,D_XD_T-1\bigr)\,f\cdot f+gh=0,
 \notag\\
 &\bigl(D_X+1\bigr)\,g\cdot h=f^2,
 \label{eq:CH-bilinear}\\
 &\bigl(c\,D_XD_T+c\,D_T-1\bigr)\,g\cdot h+f^2=0,
 \notag
\end{align}
where \(D_X\) and \(D_T\) are Hirota's bilinear differential operators,
\begin{equation*}
 D_X^mD_T^n F\cdot G
 =\left.
 (\partial_X-\partial_{X'})^m
 (\partial_T-\partial_{T'})^n
 F(X,T)G(X',T')
 \right|_{X'=X,\,T'=T},
 \qquad m,n\in\mathbb Z_{\geq0}.
\end{equation*}
Wherever \(g\) and \(h\) are nonzero, \(w\) and \(x\) are recovered from
\eqref{eq:CH-bilinear-transform}.  The second equation of
\eqref{eq:CH-bilinear} yields \(x_X=f^2/(gh)\), and therefore, where in
addition \(f\neq0\), \(\rho=gh/f^2\).  The first and third equations then imply
\begin{equation}
 \rho^2=1+cw+c\rho(\log \rho)_{XT}=1+c(w-w_{xx}).
 \label{eq:CH-bilinear-momentum}
\end{equation}
The last equality follows from \(x_X=1/\rho\) and \(x_T=w\).  The time
derivatives in \eqref{eq:CH} are taken at fixed \(x\).  Since
\(x_T=w\), the chain rule gives \(\partial_T=\partial_t+w\partial_x\).
From \(\rho=1/x_X\) we obtain \((\log\rho)_T=-w_X/x_X=-w_x\), and hence
\(\rho(\log\rho)_{XT}=\rho\,\partial_X(-w_x)=-w_{xx}\).  Thus
the density relation \eqref{eq:CH-density} is recovered.  Differentiating
\eqref{eq:CH-bilinear-momentum} at fixed \(X\) and using these relations
gives
\[
 c\,(\partial_t+w\partial_x)\,m
 =-2w_x\,(1+c\,m),
\]
which is \eqref{eq:CH-transport} multiplied by \(c=1/\kappa^2\), and is
therefore equivalent to \eqref{eq:CH}.  The \(N\)-soliton solutions
are given by the Casorati determinants \(\tau_j\) at three consecutive
values of the index \(j\),
\begin{equation}
 f=\tau_0,\qquad g=\tau_1,\qquad h=\tau_{-1},
 \qquad
 \tau_j=
 \det\left(\psi_i^{(j+\ell-1)}\right)_{1\leq i,\ell\leq N},
 \label{eq:CH-casoratian}
\end{equation}
where
\begin{equation}
 \psi_i^{(j)}
 =A_i\,(p_i-c)^j\,
 \exp\!\left(\frac{p_iX}{2c}+\frac{T}{p_i-c}\right)
 +B_i\,(-p_i-c)^j\,
 \exp\!\left(-\frac{p_iX}{2c}+\frac{T}{-p_i-c}\right).
 \label{eq:CH-casoratian-entry}
\end{equation}
The entries satisfy the dispersion relations
\begin{equation}
 \partial_T\psi_i^{(j)}=\psi_i^{(j-1)},
 \qquad
 2c\,\partial_X\psi_i^{(j)}=\psi_i^{(j+1)}+c\psi_i^{(j)}.
\end{equation}

The integrable semi-discretization of \cite{OhtaMarunoFeng} retains the
bilinear, reciprocal and determinant structures.  It is based on the four
bilinear equations
\begin{subequations}
\label{eq:intro-semidiscrete-bilinear}
\begin{align}
 \left(\frac{1-ac}{a}D_T-1\right)f_{k+1}\cdot f_k
 &=-g_{k+1}h_k,
 \\
 \left(\frac{1+ac}{a}D_T-1\right)f_{k+1}\cdot f_k
 &=-g_kh_{k+1},
 \\
 \left(\frac{1-ac}{a}D_S-D_T\right)f_{k+1}\cdot f_k
 &=D_Tg_{k+1}\cdot h_k,
 \\
 \left(\frac{1+ac}{a}D_S+D_T\right)f_{k+1}\cdot f_k
 &=D_Tg_k\cdot h_{k+1}.
\end{align}
\end{subequations}
Here \(a\) is the spatial lattice parameter and the integer \(k\) replaces
\(X\).  The variables \(T\) and \(S\) are the times of the first and second
negative flows of the Toda hierarchy, and \(S\) plays an auxiliary role.  The tau functions are again the
Casorati determinants \(\tau_j\) at three consecutive values of \(j\),
\begin{equation}
 f_k=\tau_0(k),\qquad g_k=\tau_1(k),\qquad h_k=\tau_{-1}(k),
 \qquad
 \tau_j(k)=
 \det\left(\psi_i^{(j+\ell-1)}(k)\right)_{1\leq i,\ell\leq N},
 \label{eq:intro-semidiscrete-casoratian}
\end{equation}
where
\begin{align}
 \psi_i^{(j)}(k)={}&
 A_i(p_i-c)^j(1-ap_i)^{-k}
 \exp\!\left(\frac{T}{p_i-c}+\frac{S}{(p_i-c)^2}\right)
 \notag\\
 &+B_i(-p_i-c)^j(1+ap_i)^{-k}
 \exp\!\left(-\frac{T}{p_i+c}+\frac{S}{(p_i+c)^2}\right).
 \label{eq:intro-semidiscrete-entry}
\end{align}
Relative to \eqref{eq:CH-casoratian-entry}, the spatial
exponential is replaced by the lattice plane-wave factors
\((1\mp ap_i)^{-k}\), and the auxiliary variable \(S\) enters the
exponents.  The spectral pair \(p_i-c,\,-p_i-c\) and the three
consecutive values of \(j\) are unchanged.  Set
\(\phi_k=g_k/h_k\) and define the physical variables by
\begin{align}
 w_k&=\partial_T\log\phi_k,
 \notag\\
 \delta_k&=
 2\frac{(1+ac)\phi_{k+1}-(1-ac)\phi_k}
 {(1+ac)\phi_{k+1}+(1-ac)\phi_k},
 \qquad
 x_k=x_{k_0}+\sum_{\ell=k_0}^{k-1}\delta_\ell,
 \qquad
 t=T.
 \label{eq:intro-semidiscrete-reciprocal}
\end{align}
This transformation maps the uniform lattice to the nonuniform mesh
\(x_k(T)\), whose intervals are \(\delta_k=x_{k+1}-x_k\).  We also define
the divided difference, the average and the coefficient
\begin{equation}
 (\Delta w)_k=\frac{w_{k+1}-w_k}{\delta_k},\qquad
 (Mw)_k=\frac{w_{k+1}+w_k}{2},\qquad
 Q_k=\frac{1}{c}\,
 \frac{1-4a^2c^2/\delta_k^2}{1-a^2c^2}.
 \label{eq:intro-semidiscrete-operators}
\end{equation}
Eliminating the tau functions from \eqref{eq:intro-semidiscrete-bilinear}
using \eqref{eq:intro-semidiscrete-reciprocal} gives the self-adaptive
semi-discrete CH system, which is closed in \(\delta_k\) and \(w_k\):
\begin{align}
 -2\bigl((\Delta w)_k-(\Delta w)_{k-1}\bigr)
 &+\delta_k\bigl((Mw)_k+Q_k\bigr)
 \notag\\
 &+\delta_{k-1}\bigl((Mw)_{k-1}+Q_{k-1}\bigr)=0,
 \label{eq:intro-semidiscrete-momentum}\\
 \partial_T\delta_k
 &=\left(1-\frac{\delta_k^2}{4}\right)(w_{k+1}-w_k).
 \label{eq:intro-semidiscrete-mesh}
\end{align}
The mesh intervals \(\delta_k\) evolve with \(w\) according to
\eqref{eq:intro-semidiscrete-mesh}, giving a self-adaptive moving mesh.  The
derivation of
\eqref{eq:intro-semidiscrete-momentum}--\eqref{eq:intro-semidiscrete-mesh}
from \eqref{eq:intro-semidiscrete-bilinear} is recalled in
section~\ref{subsec:time-limit}, since the fully discrete derivation
follows the same steps.

Integrable discretizations of soliton equations were developed independently
along two lines in the 1970s.  Ablowitz and Ladik
discretized the Lax pairs of soliton equations and obtained integrable
differential--difference and partial difference equations solvable by the
inverse scattering transform
\cite{AblowitzLadik1975,AblowitzLadik1976JMP,AblowitzLadik1976SAM,AblowitzLadik1977}.
In a series of papers on nonlinear partial difference equations, Hirota
discretized the Korteweg--de Vries, Toda and sine-Gordon equations in
bilinear form
\cite{Hirota1977I,Hirota1977II,Hirota1977III,Hirota1978IV,Hirota1979V},
and later proposed a discrete analogue of the generalized Toda equation
\cite{Hirota1981}, now known as the discrete Kadomtsev--Petviashvili (KP)
or Hirota--Miwa equation.  The algebraic structure of Hirota's bilinear
difference equations was clarified within Sato theory by Date, Jimbo and Miwa
\cite{DateJimboMiwa1,DateJimboMiwa2,DateJimboMiwa3,DateJimboMiwa4,DateJimboMiwa5},
and Miwa showed that the Hirota--Miwa equation serves as a master equation
for integrable hierarchies \cite{Miwa}.  For other
approaches and a historical account see \cite{SurisBook,HietarintaJoshiNijhoff}.

Feng, Maruno and Ohta \cite{FengMarunoOhtaMovingMesh} used the integrable
semi-discrete CH system as a numerical scheme for the CH equation.
They called this scheme the self-adaptive moving-mesh scheme.  In that
scheme, time integration is carried out with a
standard ODE solver, so the resulting fully discrete scheme is not
integrable.  Integrable discretizations based on discrete reciprocal
transformations have also been constructed for other soliton
equations with singular or multivalued solutions, such as cuspons and loop
solitons.  These include short-pulse-type systems, the Dym equation, the short-wave model of the CH equation, the reduced Ostrovsky equation,
modified CH equations and the Degasperis--Procesi equation
\cite{FengMarunoOhtaSP,FengInoguchiKajiwaraMarunoOhtaGeometry,
FengInoguchiKajiwaraMarunoOhtaDym,FengMarunoOhta,
FengMarunoOhtaRO,FengMarunoOhtaMCSP,
FengChenChenMarunoOhtaCSP,FengMarunoOhtaDP,FengMarunoOhtaSPMesh,
ShengYuFengmCH,FengHuShengYinYumCH}.  Several of them have also been
used as self-adaptive moving-mesh schemes.  Fully discrete analogues have
also been obtained for some of these equations
\cite{FengMarunoOhtaSP,FengInoguchiKajiwaraMarunoOhtaGeometry,
FengInoguchiKajiwaraMarunoOhtaDym,FengMarunoOhta}, but the resulting
schemes are too complicated for numerical implementation
\cite{HoriTanakaMarunoOhtaFeng}.  The first integrable fully discrete
self-adaptive moving-mesh schemes that can be used for numerical computation were
constructed recently for multi-component short-pulse-type equations
\cite{HoriTanakaMarunoOhtaFeng}.  Integrable time
discretizations are known for the finite-dimensional peakon dynamics of
the dispersionless CH equation \cite{SurisPeakon,WatanabeIwasakiTsujimoto},
and particle methods based on the integrable peakon flow were proposed as
numerical schemes for CH \cite{CamassaHuangLee2005,CamassaHuangLee2006}.
Holden and Raynaud proved the convergence of a numerical scheme based on
multipeakon approximations for the dispersionless CH equation
\cite{HoldenRaynaudMultipeakon}.  Other numerical approaches include
multisymplectic \cite{CohenOwrenRaynaud} and local discontinuous Galerkin
\cite{XuShuCH} methods.  To our knowledge,
however, an integrable full discretization of \eqref{eq:CH} with
\(\kappa\neq0\) that retains a self-adaptive moving mesh, a bilinear
tau-function structure and determinant solutions, and that can be used as
a numerical scheme, has not been reported.

In this paper, we construct such a discretization.  Its tau functions are
obtained by reduction of the tau functions of the fully discrete
two-dimensional Toda lattice (2DTL) hierarchy
\cite{Hirota1981,Miwa,DateJimboMiwa1,OhtaHirotaTsujimotoImai,Hirota},
the discrete counterpart of the 2DTL hierarchy of Ueno and Takasaki
\cite{UenoTakasaki}.  The reduction condition is preserved by every flow
of the hierarchy.
The determinant
identities underlying the bilinear equations are Pl\"ucker relations for
the Casorati tau functions of the hierarchy, and the CH reduction is
imposed on the tau functions.  The system thus inherits the bilinear
identities and infinitely many commuting flows of the hierarchy, and it
admits explicit \(N\)-soliton solutions.  The discrete
reciprocal transformation then carries this structure to the physical
variables.  A Lax pair for the fully discrete CH system and its continuum
limit to the Lax pair of the CH equation will be presented in a separate
paper.

The semi-discrete equations \eqref{eq:intro-semidiscrete-bilinear} involve
the times \(T\) and \(S\) of the first two negative flows.  We discretize them with two
Miwa shifts \(\mathcal T_l\) and \(\mathcal T_r\), with opposite parameters \(b\) and \(-b\)
\cite{Miwa}.  Under the scaling \(T=b(l-r)\), \(S=b^2(l+r)/2\), these
shifts change \((T,S)\) by \((b,b^2/2)\) and \((-b,b^2/2)\), respectively.
Since the plane-wave factors depend on \((l,r)\) through \((T,S)\) up
to terms of order \(b^2\) in the exponent, a single shift acts as
\(1\pm b\partial_T+(b^2/2)(\partial_T^2+\partial_S)+O(b^3)\), with the second-order term involving the combination
\(\partial_T^2+\partial_S\) (see section~\ref{subsec:2DTL}).  Thus a
single shift moves both \(T\) and \(S\).  By contrast, the composite
shift \(\mathcal T_l\mathcal T_r^{-1}\) advances \(T\)
by \(2b\) and leaves \(S\) unchanged.  The shifts \(\mathcal T_l\) and \(\mathcal T_r\)
correspond to the lattice coordinates \(l\) and \(r\).  We restrict to the anti-diagonal
\(l+r=0\), parametrized by \((l,r)=(n,-n)\).  The composite shift maps
\((n,-n)\) to \((n+1,-n-1)\), so it preserves the anti-diagonal.  Along
this line, one time step \(n\mapsto n+1\) is \(\mathcal T_l\mathcal T_r^{-1}\), the auxiliary
flow is fixed at \(S=0\), and the time is \(T=2bn\).

The paper is organized as follows.  Section~\ref{sec:bilinear} introduces
the Casorati determinant and the CH reduction.  We show that the reduced
determinants satisfy three bilinear equations on the anti-diagonal: one
spatial equation and two four-term equations for the time step.  We prove
these identities directly using a three-term Pl\"ucker relation and two
six-term identities obtained by Laplace expansion, and relate them to the
discrete 2DTL equations and the semi-discrete bilinear equations
\eqref{eq:intro-semidiscrete-bilinear}.  Section~\ref{sec:fully-discrete-ch}
introduces the discrete reciprocal transformation and derives an implicit
system for the mesh intervals \(\delta_k^{\,n}\) and the field \(w_k^{\,n}\).
This system consists of a fully discrete mesh equation and a momentum
relation.  Where the reciprocal transformation is defined, this system,
supplemented by finite nonzero common roots of two quadratic equations
subject to a compatibility condition on neighbouring cells, is locally
equivalent to the bilinear system, provided a constant \(\mu_0\),
which depends only on \(a\), \(b\) and \(c\), is nonzero.  In the
time-continuum limit it reduces to the semi-discrete system
\eqref{eq:intro-semidiscrete-momentum}--\eqref{eq:intro-semidiscrete-mesh},
and in the subsequent spatial limit to \eqref{eq:CH} \cite{OhtaMarunoFeng}.
Section~\ref{sec:conclusion} discusses open problems, and the
longer proofs are given in appendices~\ref{app:proof-thm22}--\ref{app:limits}.

\section{Casorati determinant solutions and the bilinear system}
\label{sec:bilinear}

Throughout, the equations are understood wherever the quantities they
involve are defined.

\subsection{Casorati determinant and the CH reduction}
\label{subsec:casorati}

We work with the Casorati determinant of the fully discrete 2DTL
hierarchy with two positive Miwa directions \(k,\bar k\), two negative
Miwa directions \(l,r\) and a continuous negative flow \(t_{-1}\).  For
\(1\leq i\leq N\), let \(p_i\) and \(\tilde p_i\) be
spectral parameters and \(A_i\) and \(B_i\) constants, and put
\begin{align}
 \Psi_i^{(j)}(k,\bar k,l,r,t_{-1})={}&
 A_i(p_i-c)^j(1-ap_i)^{-k}(1+ap_i)^{-\bar k}
 \notag\\
 &\quad{}\times
 \left(1-\frac{b}{p_i-c}\right)^{-l}
 \left(1+\frac{b}{p_i-c}\right)^{-r}
 e^{t_{-1}/(p_i-c)}
 \notag\\
 &+B_i(\tilde p_i-c)^j(1-a\tilde p_i)^{-k}(1+a\tilde p_i)^{-\bar k}
 \notag\\
 &\quad{}\times
 \left(1-\frac{b}{\tilde p_i-c}\right)^{-l}
 \left(1+\frac{b}{\tilde p_i-c}\right)^{-r}
 e^{t_{-1}/(\tilde p_i-c)},
 \label{eq:parent-entry}
\end{align}
with
\(
 \tau_j^{\,l,r}(k,\bar k,t_{-1})=
 \det(\Psi_i^{(j+\ell-1)})_{1\leq i,\ell\leq N}.
\)
The integer \(j\) is the Toda lattice index.  It corresponds to the charge
in the fermionic description
of the hierarchy in Sato theory \cite{JimboMiwa}.  Throughout, \(\Psi\)
and \(\tau\) also denote specializations of \eqref{eq:parent-entry} in
which some arguments are fixed.  We indicate explicitly which arguments
are set to zero.  Since
\((1-ac)-(1-ap_i)=a\lambda_i\) and \((1+ac)-(1+ap_i)=-a\lambda_i\) with
\(\lambda_i=p_i-c\), and likewise for \(\tilde\lambda_i=\tilde p_i-c\),
the entries \eqref{eq:parent-entry} satisfy
\begin{align}
 (1-ac)\Psi_i^{(j)}(k+1)-\Psi_i^{(j)}(k)&=a\,\Psi_i^{(j+1)}(k+1),
 \notag\\
 (1+ac)\Psi_i^{(j)}(\bar k+1)-\Psi_i^{(j)}(\bar k)
 &=-a\,\Psi_i^{(j+1)}(\bar k+1),
 \notag\\
 \Psi_i^{(j)}(l+1)-\Psi_i^{(j)}(l)&=b\,\Psi_i^{(j-1)}(l+1),
 \notag\\
 \Psi_i^{(j)}(r+1)-\Psi_i^{(j)}(r)&=-b\,\Psi_i^{(j-1)}(r+1),
 \notag\\
 \partial_{t_{-1}}\Psi_i^{(j)}&=\Psi_i^{(j-1)},
 \label{eq:parent-dispersion}
\end{align}
with unshifted arguments suppressed.  Thus \(k\) and \(\bar k\) are
positive Miwa directions, \(l\) and \(r\) are negative Miwa directions,
and \(t_{-1}\) is the time of the continuous negative flow.

The CH reduction is the spectral constraint
\begin{equation}
 \tilde p_i=-p_i.
 \label{eq:CH-two-reduction}
\end{equation}
The spectral pair of row \(i\) is then
\(
 \lambda_i=p_i-c\) and \(\tilde\lambda_i=-p_i-c
\), so that \(\lambda_i+\tilde\lambda_i=-2c\).  From now on, unless stated otherwise, \(\Psi\) and \(\tau\) denote the reduced
entries and determinant.  Under \eqref{eq:CH-two-reduction} the entries
\eqref{eq:parent-entry} become
\begin{align}
 \Psi_i^{(j)}(k,\bar k,l,r,t_{-1})={}&
 A_i(p_i-c)^j(1-ap_i)^{-k}(1+ap_i)^{-\bar k}
 \notag\\
 &\quad{}\times
 \left(1-\frac{b}{p_i-c}\right)^{-l}
 \left(1+\frac{b}{p_i-c}\right)^{-r}e^{t_{-1}/(p_i-c)}
 \notag\\
 &+B_i(-p_i-c)^j(1+ap_i)^{-k}(1-ap_i)^{-\bar k}
 \notag\\
 &\quad{}\times
 \left(1+\frac{b}{p_i+c}\right)^{-l}
 \left(1-\frac{b}{p_i+c}\right)^{-r}e^{-t_{-1}/(p_i+c)}.
 \label{eq:two-miwa-psi-short}
\end{align}
The auxiliary direction \(\bar k\) is used only to derive bilinear
identities, in section~\ref{subsec:2DTL} and appendix~\ref{app:proof-thm22}.
On the slice \(\bar k=0\), we write
\(\tau_j^{\,l,r}(k,t_{-1})=\tau_j^{\,l,r}(k,0,t_{-1})\).
On the anti-diagonal \(l+r=0\) of the \((l,r)\)-lattice, parametrized by
\((l,r)=(n,-n)\), put
\begin{equation}
 \tau_j^{\,n}(k,t_{-1})=\tau_j^{\,n,-n}(k,0,t_{-1}).
 \label{eq:anti-diagonal-identification}
\end{equation}
Its entries are
\begin{align}
 &\Psi_i^{(j)}(k,0,n,-n,t_{-1})=
 A_i(p_i-c)^j(1-ap_i)^{-k}
 \left(\frac{p_i-c+b}{p_i-c-b}\right)^n e^{t_{-1}/(p_i-c)}
 \notag\\
 &\qquad \qquad \qquad \qquad  +B_i(-p_i-c)^j(1+ap_i)^{-k}
 \left(\frac{p_i+c-b}{p_i+c+b}\right)^n e^{-t_{-1}/(p_i+c)}.
 \label{eq:anti-diagonal-entry}
\end{align}
For \(\lambda=\lambda_i\) or \(\lambda=\tilde\lambda_i\),
the even powers of \(b/\lambda\) cancel in the formal logarithmic
expansion of the time factor
\(\bigl((1+b/\lambda)/(1-b/\lambda)\bigr)^n\).  Thus its exponent
contains only odd powers of \(1/\lambda\), and in particular no
\(\lambda^{-2}\) term, which would correspond to the second negative flow.
One step \(n\mapsto n+1\) is the composite shift
\begin{equation}
 \mathcal T_l\mathcal T_r^{-1}\,\tau_j^{\,n,-n}(k,t_{-1})
 =\tau_j^{\,n+1,-n-1}(k,t_{-1}).
 \label{eq:anti-diagonal-composite-shift}
\end{equation}
Thus \(\mathcal T_l\mathcal T_r^{-1}\) preserves the anti-diagonal,
whereas \(\mathcal T_l\) alone gives
\(\tau_j^{\,n+1,-n}\), which lies off it.  The continuous variable \(t_{-1}\) enters
\eqref{eq:anti-diagonal-entry} only through the coefficients
\(A_ie^{t_{-1}/(p_i-c)}\) and \(B_ie^{-t_{-1}/(p_i+c)}\).  For the physical
system in section~\ref{sec:fully-discrete-ch} we set \(t_{-1}=0\) and write
\begin{equation}
 f_k^{\,n}=\tau_0^{\,n}(k,0),\qquad
 g_k^{\,n}=\tau_1^{\,n}(k,0),\qquad
 h_k^{\,n}=\tau_{-1}^{\,n}(k,0).
 \label{eq:Cayley-fgh}
\end{equation}

\subsection{The bilinear system}
\label{subsec:bilinear-system}

Define the coefficients
\begin{align}
 \mu_1&=\frac{ab(2c-b)}{2c(1-ac)},&
 \nu_1&=
 \frac{ab(2c+b)(1+ac)}
 {2c(1-ac+ab)(1+ac+ab)},
 \notag\\
 \mu_2&=\frac{ab(2c+b)}{2c(1+ac)},&
 \nu_2&=
 \frac{ab(2c-b)(1-ac)}
 {2c(1-ac+ab)(1+ac+ab)},
 \notag\\
 \mu_0&=1-\mu_1-\mu_2,&
 \nu_0&=1-\nu_1-\nu_2.
 \label{eq:Cayley-coefficients}
\end{align}
Substituting \(\mu_1,\mu_2\) and \(\nu_1,\nu_2\) into the last line gives
\begin{equation}
 \mu_0=\frac{(1-ab)^2-a^2c^2}{1-a^2c^2},
 \qquad
 \nu_0=\frac{1-a^2c^2}{(1+ab)^2-a^2c^2}.
 \label{eq:Cayley-mu0-nu0}
\end{equation}

\begin{theorem}
\label{thm:direct-Casoratian-bilinear}
For every \(N\geq1\), all constants \(A_i,B_i\) and every fixed \(t_{-1}\), the
tau functions \(\tau_j^{\,n}(k)=\tau_j^{\,n}(k,t_{-1})\) of
\eqref{eq:anti-diagonal-identification} satisfy, for all integers \(j\),
\(k\) and \(n\),
\begin{align}
 &\mu_0\tau_j^{\,n+1}(k+1)\tau_j^{\,n}(k)
 -\tau_j^{\,n}(k+1)\tau_j^{\,n+1}(k)
 \notag\\
 &\quad{}
 +\mu_1\tau_{j+1}^{\,n}(k+1)\tau_{j-1}^{\,n+1}(k)
 +\mu_2\tau_{j+1}^{\,n+1}(k)\tau_{j-1}^{\,n}(k+1)=0,
 \label{eq:direct-main-bilinear-1}\\
 &\nu_0\tau_j^{\,n+1}(k+1)\tau_j^{\,n}(k)
 -\tau_j^{\,n}(k+1)\tau_j^{\,n+1}(k)
 \notag\\
 &\quad{}
 +\nu_1\tau_{j+1}^{\,n+1}(k+1)\tau_{j-1}^{\,n}(k)
 +\nu_2\tau_{j+1}^{\,n}(k)\tau_{j-1}^{\,n+1}(k+1)=0,
 \label{eq:direct-main-bilinear-2}\\
 &(1+ac)\tau_{j+1}^{\,n}(k+1)\tau_{j-1}^{\,n}(k)
 -(1-ac)\tau_{j+1}^{\,n}(k)\tau_{j-1}^{\,n}(k+1)
 \notag\\
 &\hspace{35mm}{}=2ac\,\tau_j^{\,n}(k+1)\tau_j^{\,n}(k).
 \label{eq:direct-main-spatial}
\end{align}
\end{theorem}

In particular, the three tau functions \eqref{eq:Cayley-fgh} satisfy
\begin{align}
 &\mu_0 f_{k+1}^{\,n+1}f_k^{\,n}
 -f_{k+1}^{\,n}f_k^{\,n+1}
 +\mu_1 g_{k+1}^{\,n}h_k^{\,n+1}
 +\mu_2 g_k^{\,n+1}h_{k+1}^{\,n}=0,
 \label{eq:Cayley-bilinear-1}\\
 &\nu_0 f_{k+1}^{\,n+1}f_k^{\,n}
 -f_{k+1}^{\,n}f_k^{\,n+1}
 +\nu_1 g_{k+1}^{\,n+1}h_k^{\,n}
 +\nu_2 g_k^{\,n}h_{k+1}^{\,n+1}=0,
 \label{eq:Cayley-bilinear-2}\\
 &(1+ac)g_{k+1}^{\,n}h_k^{\,n}
 -(1-ac)g_k^{\,n}h_{k+1}^{\,n}
 =2ac f_{k+1}^{\,n}f_k^{\,n}.
 \label{eq:Cayley-spatial}
\end{align}
These three equations form the bilinear system for the fully discrete CH
equation.  All the tau functions lie on the anti-diagonal, where the
auxiliary time \(S\) is fixed at zero (see section~\ref{subsec:2DTL}), so no
\(S\)-dependence appears.  By contrast, two of the four semi-discrete
equations \eqref{eq:intro-semidiscrete-bilinear} contain \(D_S\), and
\(\partial_S\log(f_{k+1}/f_k)\) has to be eliminated to obtain the
semi-discrete CH system (section~\ref{subsec:time-limit}).

The proof of theorem~\ref{thm:direct-Casoratian-bilinear}, given in
appendix~\ref{app:proof-thm22}, uses only determinant identities.  We write
the Casorati determinant in a polynomial form with six independent lattice
directions.  Under the parameter specialization and the restriction of
the lattice variables described in appendix~\ref{app:direct-specialization},
this form differs from \eqref{eq:anti-diagonal-identification} only by a
unit-triangular column change and a separable gauge factor, neither of
which affects the bilinear identities.  Before any reduction, a three-term
Pl\"ucker relation gives a spatial identity, and the Laplace expansion of
an identically vanishing \(2N\times2N\) block determinant gives two
six-term identities.  After the CH reduction and the restriction to the
anti-diagonal, the two six-term identities have proportional coefficients
on pairs of bilinear products, so each of two linear combinations removes
two unwanted products and gives a four-term relation.  Specializing the
auxiliary parameters then turns these two relations and the spatial
identity into
\eqref{eq:direct-main-bilinear-1}--\eqref{eq:direct-main-spatial}, with
the coefficients \(\mu_i\) and \(\nu_i\) of \eqref{eq:Cayley-coefficients}.  This argument is written for \(N\geq3\), and the
cases \(N=1,2\) follow from \(N=3\) by a degeneration argument.  The
identities used are of Fay (Pl\"ucker) type
\cite{Fay,Miwa,OhtaHirotaTsujimotoImai}.  The advantage of the direct proof is that
it gives the coefficients explicitly.

\subsection{Discrete 2DTL equations and the continuous negative flow}
\label{subsec:2DTL}

Before the CH reduction \eqref{eq:CH-two-reduction} is imposed, that is,
with \(p_i\) and \(\tilde p_i\) independent, the Casorati determinant
\(\tau_j^{\,l,r}(k,\bar k,t_{-1})\) built from the entries
\eqref{eq:parent-entry} satisfies the discrete 2DTL equations of Hirota
and Miwa
\cite{Hirota1981,Miwa,OhtaHirotaTsujimotoImai,Hirota} in the present
normalization, together with their semi-discrete versions in which the
negative direction is the continuous flow \(t_{-1}\).
\begin{lemma}
\label{lem:parent-2DTL}
Let \(\tau_j^{\,l,r}(k,\bar k,t_{-1})\) be the Casorati determinant with
the unreduced entries \eqref{eq:parent-entry}, in which \(p_i\) and
\(\tilde p_i\) are independent.  Then, for every \(j\in\mathbb Z\), with
all other arguments unchanged and omitted from the notation,
\begin{align}
 &(1-\gamma_l)\,\tau_j^{\,l+1}(k+1)\tau_j^{\,l}(k)
 -\tau_j^{\,l}(k+1)\tau_j^{\,l+1}(k)
% \notag\\
% &\hspace{25mm}{}
 +\gamma_l\,\tau_{j+1}^{\,l}(k+1)\tau_{j-1}^{\,l+1}(k)=0,
 \label{eq:parent-2DTL-k}\\
 &(1-\bar\gamma_l)\,\tau_j^{\,l+1}(\bar k+1)\tau_j^{\,l}(\bar k)
 -\tau_j^{\,l}(\bar k+1)\tau_j^{\,l+1}(\bar k)
% \notag\\
% &\hspace{25mm}{}
 +\bar\gamma_l\,\tau_{j+1}^{\,l}(\bar k+1)\tau_{j-1}^{\,l+1}(\bar k)=0,
 \label{eq:parent-2DTL-kbar}
\end{align}
where
\begin{equation}
 \gamma_l=\frac{ab}{1-ac},\qquad
 \bar\gamma_l=-\frac{ab}{1+ac}.
 \label{eq:parent-2DTL-coefficients}
\end{equation}
The identities in the \(r\)-direction are obtained by replacing
\(b\) with \(-b\).  Moreover, with all other
arguments unchanged and omitted from the notation,
\begin{align}
 &\left(\frac{1-ac}{a}D_{t_{-1}}-1\right)
 \tau_j(k+1)\cdot\tau_j(k)
 +\tau_{j+1}(k+1)\tau_{j-1}(k)=0,
 \label{eq:parent-2DTL-kt}\\
 &\left(\frac{1+ac}{a}D_{t_{-1}}+1\right)
 \tau_j(\bar k+1)\cdot\tau_j(\bar k)
 -\tau_{j+1}(\bar k+1)\tau_{j-1}(\bar k)=0.
 \label{eq:parent-2DTL-kbart}
\end{align}
These are the semi-discrete 2DTL equations in which the negative
direction is the continuous flow \(t_{-1}\) instead of a Miwa shift.
\end{lemma}
The proof is given in appendix~\ref{app:proofs-sec2}.  The continuous
identities \eqref{eq:parent-2DTL-kt} and \eqref{eq:parent-2DTL-kbart}
contain no shift in \(l\) or \(r\).  They therefore remain valid after the
CH reduction on every slice of fixed \((l,r)\), without any limit
\(b\to0\), and lemma~\ref{lem:spatial-reduction} uses them in this form.

\begin{lemma}
\label{lem:spatial-reduction}
Let \(\tau_j(k,\bar k,t_{-1})=\tau_j^{\,0,0}(k,\bar k,t_{-1})\) be
the Casorati determinant with the reduced entries
\begin{align}
 \Psi_i^{(j)}(k,\bar k,0,0,t_{-1})={}&
 A_i(p_i-c)^j(1-ap_i)^{-k}(1+ap_i)^{-\bar k}e^{t_{-1}/(p_i-c)}
 \notag\\
 &+B_i(-p_i-c)^j(1+ap_i)^{-k}(1-ap_i)^{-\bar k}e^{-t_{-1}/(p_i+c)},
 \label{eq:spatial-reduction-entry}
\end{align}
which retain the two opposite \(k\)- and \(\bar k\)-directions, and
write \(\tau_j(k,t_{-1})=\tau_j(k,0,t_{-1})\) for the restriction to
\(\bar k=0\).  Then
\begin{align}
 &\left(\frac{1-ac}{a}D_{t_{-1}}-1\right)
 \tau_0(k+1)\cdot\tau_0(k)
 +\tau_1(k+1)\tau_{-1}(k)=0,
 \label{eq:spatial-continuous-1-short}\\
 &\left(\frac{1+ac}{a}D_{t_{-1}}-1\right)
 \tau_0(k+1)\cdot\tau_0(k)
 +\tau_1(k)\tau_{-1}(k+1)=0.
 \label{eq:spatial-continuous-2-short}
\end{align}
Consequently,
\begin{align}
 &(1+ac)\tau_1(k+1)\tau_{-1}(k)
 -(1-ac)\tau_1(k)\tau_{-1}(k+1)
 %\notag\\[-1mm]
 %&\hspace{35mm}
 =2ac\,\tau_0(k+1)\tau_0(k).
 \label{eq:spatial-reduction}
\end{align}
\end{lemma}
Lemma~\ref{lem:spatial-reduction} is stated for \(\tau_0\) and
\(\tau_{\pm1}\).  It also holds with \(\tau_0,\tau_{\pm1}\) replaced by
\(\tau_j,\tau_{j\pm1}\) for any integer \(j\), since shifting \(j\) by \(m\)
amounts to replacing \(A_i\) and \(B_i\) by \(A_i(p_i-c)^m\) and
\(B_i(-p_i-c)^m\).  Since the anti-diagonal entries
\eqref{eq:anti-diagonal-entry} are the entries
\eqref{eq:spatial-reduction-entry} at \(\bar k=0\) with the \(k\)- and
\(t_{-1}\)-independent constants
\(A_i\bigl((p_i-c+b)/(p_i-c-b)\bigr)^{n}\) and
\(B_i\bigl((p_i+c-b)/(p_i+c+b)\bigr)^{n}\) in place of \(A_i\) and \(B_i\),
lemma~\ref{lem:spatial-reduction} gives, for every \(n\) and every \(j\),
with the common argument \(t_{-1}\) suppressed,
\begin{align}
 &\left(\frac{1-ac}{a}D_{t_{-1}}-1\right)
 \tau_j^{\,n}(k+1)\cdot\tau_j^{\,n}(k)
 +\tau_{j+1}^{\,n}(k+1)\tau_{j-1}^{\,n}(k)=0,
 \label{eq:anti-diagonal-t1}\\
 &\left(\frac{1+ac}{a}D_{t_{-1}}-1\right)
 \tau_j^{\,n}(k+1)\cdot\tau_j^{\,n}(k)
 +\tau_{j+1}^{\,n}(k)\tau_{j-1}^{\,n}(k+1)=0.
 \label{eq:anti-diagonal-t2}
\end{align}
Multiplying the first equation by \(1+ac\) and the second by \(1-ac\) and
subtracting gives the spatial equation \eqref{eq:direct-main-spatial}
again.  The four-term equations of
theorem~\ref{thm:direct-Casoratian-bilinear} govern the discrete time
\(n\), while \eqref{eq:anti-diagonal-t1} and \eqref{eq:anti-diagonal-t2}
describe the commuting continuous flow \(t_{-1}\).  In the continuum limit
the entries depend on \(t_{-1}\) and \(T=2bn\) only through \(T+t_{-1}\)
(see section~\ref{subsec:time-limit}), so \(t_{-1}\) and \(T\) generate
the same flow in this limit.

With \(l\) and \(r\) independent, the two opposite Miwa shifts reproduce
the semi-discrete bilinear equations \eqref{eq:intro-semidiscrete-bilinear}
in a continuum limit.  Set
\begin{equation}
 T=b(l-r),\qquad S=\frac{b^2}{2}(l+r).
 \label{eq:two-miwa-scaling-short}
\end{equation}
For this limiting calculation, we extend the plane-wave factors to
continuous \(l,r\) using the branches of \(\log(1\pm b/\lambda)\)
that vanish at \(b=0\).  For
\(\lambda=\lambda_i\) or \(\lambda=\tilde\lambda_i\), expanding the logarithm gives
\begin{equation}
 (1-b/\lambda)^{-l}(1+b/\lambda)^{-r}
 =\exp\!\left(\frac{T}{\lambda}+\frac{S}{\lambda^2}
 +O(b^2)\right)
 \label{eq:two-miwa-plane-wave-short}
\end{equation}
as \(b\to0\) with \(T\) and \(S\) fixed.  In the limit, the right-hand side
becomes the plane-wave factor of the semi-discrete entries
\eqref{eq:intro-semidiscrete-entry}, in which \(T\) and \(S\) are the times of
the first and second negative flows.  Thus the difference \(l-r\) of the two Miwa
coordinates discretizes \(T\), and their sum \(l+r\) discretizes \(S\).
\begin{proposition}
\label{prop:two-miwa-limit-short}
Let \(b\to0\) with \(T\) and \(S\) in \eqref{eq:two-miwa-scaling-short}
fixed.  For the reduced Casorati determinant
\(\tau_j^{\,l,r}(k,t_{-1})\), the discrete 2DTL equations of
lemma~\ref{lem:parent-2DTL} in the \(l\)- and \(r\)-directions,
converted by the CH reduction into the four identities
\eqref{eq:two-miwa-four-identities-short} of
appendix~\ref{app:proofs-sec2}, reduce as \(b\to0\) at fixed
\((T,S)\) to the four semi-discrete CH bilinear equations
\eqref{eq:intro-semidiscrete-bilinear}.
\end{proposition}
The proof is given in appendix~\ref{app:proofs-sec2}.  The first two
equations of \eqref{eq:intro-semidiscrete-bilinear} follow from the terms
of order \(b\), and the last two from those of order \(b^2\), using the
first two equations and their \(T\)-derivatives.
Proposition~\ref{prop:two-miwa-limit-short} requires \(l\) and \(r\) to
vary independently, since the equations
\eqref{eq:intro-semidiscrete-bilinear} contain derivatives with respect to
both \(T\) and \(S\).  On the anti-diagonal \((l,r)=(n,-n)\), the scaling
\eqref{eq:two-miwa-scaling-short} gives \(T=2bn\) and \(S\equiv0\), so
\(S\) cannot vary there.  Hence the two equations of
\eqref{eq:intro-semidiscrete-bilinear} that contain \(D_S\) cannot be
obtained by taking the limit \(b\to0\) on the anti-diagonal.  On the
anti-diagonal, the continuum limit is instead taken for the nonlinear
system in proposition~\ref{prop:Cayley-local-limit} below.  The limit is
the semi-discrete CH system
\eqref{eq:intro-semidiscrete-momentum}--\eqref{eq:intro-semidiscrete-mesh},
from which \(\partial_S\log(f_{k+1}/f_k)\) has already been eliminated.

\section{The fully discrete Camassa--Holm system}
\label{sec:fully-discrete-ch}

Following \cite{OhtaMarunoFeng}, we first divide the bilinear equations
\eqref{eq:Cayley-bilinear-1}--\eqref{eq:Cayley-spatial} by common products
of tau functions and obtain a quotient system for \(u=g/f\), \(v=h/f\) and
\(\Gamma\) (section~\ref{sec:local-derivation}).  We then apply a discrete
reciprocal transformation and derive equations for the mesh interval
\(\delta\) and the field \(w\) (section~\ref{subsec:physical}).  Since this
step eliminates variables, we also state the conditions under which the
quotient variables can be reconstructed from \(\delta\) and \(w\).

Throughout this section \(t_{-1}=0\).  All statements are local.
Along the anti-diagonal,
\eqref{eq:two-miwa-scaling-short} gives \(T=2bn\).  Since \(t=T\), the
physical time is \(t=2bn\), and one time step \(n\mapsto n+1\) advances
\(t\) by \(2b\).

\subsection{Quotient form of the fully discrete CH system}
\label{sec:local-derivation}

Define
\begin{equation}
 u_k^{\,n}=\frac{g_k^{\,n}}{f_k^{\,n}},\qquad
 v_k^{\,n}=\frac{h_k^{\,n}}{f_k^{\,n}},
 \label{eq:Cayley-uv}
\end{equation}
and the ratio
\begin{equation}
 \Gamma_k^{\,n}=
 \frac{f_{k+1}^{\,n+1}f_k^{\,n}}
 {f_{k+1}^{\,n}f_k^{\,n+1}}.
 \label{eq:Cayley-Gamma}
\end{equation}

\begin{theorem}
\label{thm:Cayley-quotient-FDCH}
Let \(f\), \(g\), \(h\) satisfy the bilinear system
\eqref{eq:Cayley-bilinear-1}--\eqref{eq:Cayley-spatial}.
Then
%on this region, 
the ratios \eqref{eq:Cayley-uv} and
\eqref{eq:Cayley-Gamma} satisfy
\begin{align}
 &\mu_0\Gamma_k^{\,n}
 =1-\mu_1u_{k+1}^{\,n}v_k^{\,n+1}
 -\mu_2u_k^{\,n+1}v_{k+1}^{\,n},
 \label{eq:Cayley-quotient-1}\\
 &\Gamma_k^{\,n}\bigl(
 \nu_0+\nu_1u_{k+1}^{\,n+1}v_k^{\,n}
 +\nu_2u_k^{\,n}v_{k+1}^{\,n+1}
 \bigr)=1,
 \label{eq:Cayley-quotient-2}\\
 &(1+ac)u_{k+1}^{\,n}v_k^{\,n}
 -(1-ac)u_k^{\,n}v_{k+1}^{\,n}
 =2ac.
 \label{eq:Cayley-nonlinear-spatial}
\end{align}
In particular, the Casorati determinants \eqref{eq:Cayley-fgh} give
\(N\)-soliton solutions of
\eqref{eq:Cayley-quotient-1}--\eqref{eq:Cayley-nonlinear-spatial}.
Put
\begin{equation}
 \phi_k^{\,n}=\frac{u_k^{\,n}}{v_k^{\,n}},\qquad
 \rho_k^{\,n}=u_k^{\,n}v_k^{\,n},
 \label{eq:Cayley-phi-rho}
\end{equation}
fix a choice of \(\log\phi_k^{\,n}\) at every site, and
introduce the reciprocal potential
\begin{equation}
 Y_k^{\,n}=\log\phi_k^{\,n}
 +k\log\frac{1+ac}{1-ac}.
 \label{eq:Cayley-Y}
\end{equation}
The discrete reciprocal transformation defines the mesh interval
\(\delta_k^{\,n}\) and the field \(w_k^{\,n}\) by
\begin{align}
 \delta_k^{\,n}&=
 2\frac{(1+ac)u_{k+1}^{\,n}v_k^{\,n}
 -(1-ac)u_k^{\,n}v_{k+1}^{\,n}}
 {(1+ac)u_{k+1}^{\,n}v_k^{\,n}
 +(1-ac)u_k^{\,n}v_{k+1}^{\,n}},&
 w_k^{\,n}&=\frac{1}{2b}
 \log\frac{\phi_k^{\,n+1}}{\phi_k^{\,n}}.
 \label{eq:Cayley-physical-variables}
\end{align}
These are the fully discrete analogues of
\eqref{eq:intro-semidiscrete-reciprocal}, in which \(\partial_T\) is
replaced by the difference quotient with respect to \(T=2bn\).  Both can be
expressed in terms of differences of \(Y\):
\begin{equation}
 w_k^{\,n}=\frac{Y_k^{\,n+1}-Y_k^{\,n}}{2b},
 \qquad
 \delta_k^{\,n}
 =2\tanh\frac{Y_{k+1}^{\,n}-Y_k^{\,n}}{2}.
 \label{eq:Cayley-Y-variables}
\end{equation}
%Here \(\log(\phi_k^{\,n+1}/\phi_k^{\,n})\) in
%\eqref{eq:Cayley-physical-variables} means
%\(\log\phi_k^{\,n+1}-\log\phi_k^{\,n}\) with the chosen values.  
%The mesh interval \(\delta_k^{\,n}\) and its relations to \(\phi\) and \(\rho\)
%derived below do not depend on this choice,
%whereas \(w_k^{\,n}\) changes by an integer multiple of \(\pi\mathrm i/b\).  
The definition of \(\delta_k^{\,n}\) is equivalent to
\begin{equation}
 \frac{\phi_{k+1}^{\,n}}{\phi_k^{\,n}}
 =\frac{1-ac}{1+ac}\,
 \frac{1+\delta_k^{\,n}/2}{1-\delta_k^{\,n}/2},
 \label{eq:Cayley-phi-delta}
\end{equation}
and the spatial equation \eqref{eq:Cayley-nonlinear-spatial} then gives
\begin{equation}
 \rho_{k+1}^{\,n}\rho_k^{\,n}
 =P(\delta_k^{\,n}),
 \qquad
 P(\delta)=\frac{4a^2c^2}{1-a^2c^2}\,
 \frac{1-\delta^2/4}{\delta^2}.
 \label{eq:Cayley-rho-delta}
\end{equation}
\end{theorem}

\begin{proof}
Dividing \eqref{eq:Cayley-bilinear-1} by \(f_{k+1}^{\,n}f_k^{\,n+1}\)
gives \eqref{eq:Cayley-quotient-1}.  Dividing
\eqref{eq:Cayley-bilinear-2} by the same product and using
\[
 \frac{g_{k+1}^{\,n+1}h_k^{\,n}}{f_{k+1}^{\,n}f_k^{\,n+1}}
 =\Gamma_k^{\,n}u_{k+1}^{\,n+1}v_k^{\,n},
 \qquad
 \frac{g_k^{\,n}h_{k+1}^{\,n+1}}{f_{k+1}^{\,n}f_k^{\,n+1}}
 =\Gamma_k^{\,n}u_k^{\,n}v_{k+1}^{\,n+1}
\]
gives \eqref{eq:Cayley-quotient-2}.  Dividing \eqref{eq:Cayley-spatial}
by \(f_{k+1}^{\,n}f_k^{\,n}\) gives \eqref{eq:Cayley-nonlinear-spatial}.
The statement on \(N\)-soliton solutions then follows from
theorem~\ref{thm:direct-Casoratian-bilinear}.

The \(k\)-dependent term in \eqref{eq:Cayley-Y} is independent of \(n\),
so the definition of \(w_k^{\,n}\) in \eqref{eq:Cayley-physical-variables}
gives the first formula in \eqref{eq:Cayley-Y-variables}.  For the mesh
variable, set
\[
 \mathcal N^{+}=(1+ac)u_{k+1}^{\,n}v_k^{\,n},\qquad
 \mathcal N^{-}=(1-ac)u_k^{\,n}v_{k+1}^{\,n}.
\]
Then
\[
 \frac{\mathcal N^{+}}{\mathcal N^{-}}
 =\frac{1+ac}{1-ac}\,\frac{\phi_{k+1}^{\,n}}{\phi_k^{\,n}}
 =\exp\bigl(Y_{k+1}^{\,n}-Y_k^{\,n}\bigr),
\]
and the definition of \(\delta_k^{\,n}\) in
\eqref{eq:Cayley-physical-variables} reads
\[
 \delta_k^{\,n}
 =2\,\frac{\mathcal N^{+}-\mathcal N^{-}}{\mathcal N^{+}+\mathcal N^{-}}
 =2\tanh\frac{Y_{k+1}^{\,n}-Y_k^{\,n}}{2},
\]
which is the second formula in \eqref{eq:Cayley-Y-variables}.  Solving
this relation for \(\mathcal N^{+}/\mathcal N^{-}\) gives
\(\mathcal N^{+}/\mathcal N^{-}=(1+\delta_k^{\,n}/2)/(1-\delta_k^{\,n}/2)\),
which is \eqref{eq:Cayley-phi-delta}.  Finally,
\eqref{eq:Cayley-nonlinear-spatial} gives
\(\mathcal N^{+}-\mathcal N^{-}=2ac\), hence
\(\mathcal N^{+}+\mathcal N^{-}=4ac/\delta_k^{\,n}\), and
\[
 (1-a^2c^2)\rho_{k+1}^{\,n}\rho_k^{\,n}
 =\mathcal N^{+}\mathcal N^{-}
 =\frac{(\mathcal N^{+}+\mathcal N^{-})^2-(\mathcal N^{+}-\mathcal N^{-})^2}{4}
 =\frac{4a^2c^2\bigl(1-(\delta_k^{\,n})^2/4\bigr)}{(\delta_k^{\,n})^2},
\]
which gives \eqref{eq:Cayley-rho-delta}.
\end{proof}

The mesh intervals determine the physical mesh coordinates up to an
additive constant at each time level.  For a reference index \(k_0\), put
\begin{equation}
 x_k^{\,n}=x_{k_0}^{\,n}+\sum_{\ell=k_0}^{k-1}\delta_\ell^{\,n}
 \quad(k>k_0),
 \qquad
 x_k^{\,n}=x_{k_0}^{\,n}-\sum_{\ell=k}^{k_0-1}\delta_\ell^{\,n}
 \quad(k<k_0),
 \label{eq:Cayley-physical-coordinate}
\end{equation}
so that \(\delta_k^{\,n}=x_{k+1}^{\,n}-x_k^{\,n}\).  We call the interval
between neighbouring mesh points \(x_k^{\,n}\) and \(x_{k+1}^{\,n}\) the link
\((k,k+1)\).  

Put
\[
 L_k^{\,n}=1-\mu_1u_{k+1}^{\,n}v_k^{\,n+1}-\mu_2u_k^{\,n+1}v_{k+1}^{\,n},
 \qquad
 M_k^{\,n}=\nu_0+\nu_1u_{k+1}^{\,n+1}v_k^{\,n}+\nu_2u_k^{\,n}v_{k+1}^{\,n+1},
\]
so that \eqref{eq:Cayley-quotient-1} and \eqref{eq:Cayley-quotient-2} read
\(\mu_0\Gamma_k^{\,n}=L_k^{\,n}\) and \(\Gamma_k^{\,n}M_k^{\,n}=1\).
Multiplying the first equation by \(M_k^{\,n}\) and using the second
eliminates \(\Gamma\) and gives
\begin{equation}
 L_k^{\,n}M_k^{\,n}=\mu_0.
 \label{eq:Cayley-nonlinear-uv}
\end{equation}
If \(\mu_0\neq0\), then \eqref{eq:Cayley-nonlinear-uv} implies
\(L_k^{\,n}M_k^{\,n}\neq0\).  The quotient equations
\eqref{eq:Cayley-quotient-1}--\eqref{eq:Cayley-quotient-2} are then recovered
by setting
\begin{equation}
 \Gamma_k^{\,n}=\frac{L_k^{\,n}}{\mu_0}
 =\frac{1}{M_k^{\,n}}.
 \label{eq:Cayley-Gamma-recovery}
\end{equation}
Thus \eqref{eq:Cayley-nonlinear-uv} is equivalent to
\eqref{eq:Cayley-quotient-1}--\eqref{eq:Cayley-quotient-2} wherever
\eqref{eq:Cayley-Gamma-recovery} is defined.

Once a nonzero field \(\Gamma_k^{\,n}\) has been recovered, \(f\) can be
reconstructed locally from \eqref{eq:Cayley-Gamma} by
\[
 f_{k+1}^{\,n+1}
 =\Gamma_k^{\,n}\frac{f_{k+1}^{\,n}f_k^{\,n+1}}{f_k^{\,n}},
\]
starting from nonzero values of \(f\) on one time level and at
one site \(k=k_0\) for all \(n\).  With these data fixed, the
reconstruction is unique.  Different choices of nonzero data multiply \(f\)
by a factor \(\alpha_k\beta_n\).  Setting \(g=uf\) and \(h=vf\) then
recovers the three bilinear equations, and the factor \(\alpha_k\beta_n\)
multiplies \(f\), \(g\) and \(h\) alike, which leaves the bilinear
equations invariant.  Thus, for \(\mu_0\neq0\), the elimination
of \(\Gamma\) is locally reversible.  Solving
\eqref{eq:Cayley-nonlinear-uv} together with the spatial equation
\eqref{eq:Cayley-nonlinear-spatial} at level \(n+1\) gives an explicit
recursion in \(k\) for the new time level, which requires the values of
\(u\) and \(v\) at one site of that level (appendix~\ref{app:proof-thm33}).

\subsection{Equations for the physical variables}
\label{subsec:physical}

We now eliminate \(u\) and \(v\) in favour of \(\delta\) and \(w\), which
are the fully discrete counterparts of the mesh interval and the
dependent variable of \cite{OhtaMarunoFeng}.  The elimination uses the
auxiliary variable
\begin{equation}
 E_k^{\,n}=\frac{u_k^{\,n+1}}{u_k^{\,n}}\,e^{-bw_k^{\,n}}
 =\frac{v_k^{\,n+1}}{v_k^{\,n}}\,e^{\,bw_k^{\,n}},
 \qquad
 \bigl(E_k^{\,n}\bigr)^2=\frac{\rho_k^{\,n+1}}{\rho_k^{\,n}}.
 \label{eq:Cayley-E}
\end{equation}
The two expressions for \(E_k^{\,n}\) agree because
\(\phi_k^{\,n+1}/\phi_k^{\,n}=e^{2bw_k^{\,n}}\) by
\eqref{eq:Cayley-physical-variables}, and their product gives the second
relation in \eqref{eq:Cayley-E}.  Thus \(E_k^{\,n}\) measures the change of
\(\rho\) over one time step.  Since \(T=2bn\), it is the fully discrete
counterpart of the quantity \(\sigma_k=\partial_T\log\rho_k\) used in the
semi-discrete elimination of section~\ref{subsec:time-limit}.  Under the
assumptions of proposition~\ref{prop:Cayley-local-limit} there,
\(E_k^{\,n}=1+b\sigma_k+O(b^2)\) as \(b\to0\).  The relation
\((E_k^{\,n})^2=\rho_k^{\,n+1}/\rho_k^{\,n}\) alone determines
\(E_k^{\,n}\) only up to sign.  For a given quotient solution, the
definition of \(E_k^{\,n}\) in \eqref{eq:Cayley-E} fixes its sign.
We also use the spatial products
\begin{align}
 \mathcal U_k^{\,n}
 &=u_{k+1}^{\,n}v_k^{\,n}
 =\frac{2ac}{1+ac}\,
   \frac{1+\delta_k^{\,n}/2}{\delta_k^{\,n}},
 \notag\\
 \mathcal V_k^{\,n}
 &=u_k^{\,n}v_{k+1}^{\,n}
 =\frac{2ac}{1-ac}\,
   \frac{1-\delta_k^{\,n}/2}{\delta_k^{\,n}}.
 \label{eq:Cayley-spatial-products}
\end{align}
These identities follow by solving
\eqref{eq:Cayley-nonlinear-spatial} together with the definition of
\(\delta_k^{\,n}\).  Define the function
\begin{equation}
 F_k^{\,n}(\delta)=
 \frac{a^2b}{(1-a^2c^2)\delta}
 \left[(2c-b)\left(1+\frac{\delta}2\right)e^{-bw_k^{\,n}}
 +(2c+b)\left(1-\frac{\delta}2\right)e^{bw_k^{\,n}}\right],
 \label{eq:Cayley-F}
\end{equation}
and the constant
\begin{equation}
 \Lambda=
 \frac{a^2b^2\bigl(a^2b^2-2(1+a^2c^2)\bigr)}
 {(1-a^2c^2)^2}.
 \label{eq:Cayley-lambda}
\end{equation}
By \eqref{eq:Cayley-mu0-nu0}, \(\Lambda=\mu_0/\nu_0-1\).  The relations
\eqref{eq:Cayley-E} and \eqref{eq:Cayley-spatial-products} give
\(L_k^{\,n}=1-E_k^{\,n}F_k^{\,n}(\delta_k^{\,n})\) directly.  The second
factor \(M_k^{\,n}\) contains \(E_{k+1}^{\,n}\) and \(w_{k+1}^{\,n}\).
After these are eliminated with the compatibility condition and the mesh
equation below (appendix~\ref{app:proof-thm33}), it becomes
\[
 M_k^{\,n}=\nu_0\Bigl(1-\frac{F_k^{\,n}(-\delta_k^{\,n+1})}{E_k^{\,n}}\Bigr).
\]
Hence \eqref{eq:Cayley-nonlinear-uv}, multiplied by \(E_k^{\,n}/\nu_0\),
becomes after rearrangement the first of the two quadratics below.  The
second arises in the same way from the cell \((k-1,n)\), rewritten in terms
of \(E_k^{\,n}\) and \(w_k^{\,n}\).  For this reason \(F_k^{\,n}\), whose
indices record only its dependence on \(w_k^{\,n}\), is also evaluated at
the mesh intervals of the neighbouring link \((k-1,k)\).

Consider the two quadratic equations for an unknown \(E\),
\begin{align}
 &F_k^{\,n}(\delta_k^{\,n})E^2
 +\Bigl[
 \Lambda-F_k^{\,n}(\delta_k^{\,n})
 F_k^{\,n}(-\delta_k^{\,n+1})
 \Bigr]E
 +F_k^{\,n}(-\delta_k^{\,n+1})=0,
 \notag\\
 &F_k^{\,n}(-\delta_{k-1}^{\,n})E^2
 +\Bigl[
 \Lambda-F_k^{\,n}(-\delta_{k-1}^{\,n})
 F_k^{\,n}(\delta_{k-1}^{\,n+1})
 \Bigr]E
 +F_k^{\,n}(\delta_{k-1}^{\,n+1})=0.
 \label{eq:Cayley-two-quadratics}
\end{align}
For every quotient solution, \(E=E_k^{\,n}\) is a common root of both
equations.  The roots at neighbouring sites are not independent.  By
\eqref{eq:Cayley-E},
\[
 E_k^{\,n}E_{k+1}^{\,n}
 =e^{b(w_{k+1}^{\,n}-w_k^{\,n})}
 \frac{\mathcal V_k^{\,n+1}}{\mathcal V_k^{\,n}},
\]
and \eqref{eq:Cayley-spatial-products} expresses the right-hand side
through the mesh intervals.  Hence, with
\begin{equation}
 C_k^{\,n}=
 e^{b(w_{k+1}^{\,n}-w_k^{\,n})}
 \frac{\delta_k^{\,n}(1-\delta_k^{\,n+1}/2)}
 {\delta_k^{\,n+1}(1-\delta_k^{\,n}/2)},
 \label{eq:Cayley-C}
\end{equation}
the roots satisfy the compatibility condition
\begin{equation}
 E_k^{\,n}E_{k+1}^{\,n}=C_k^{\,n}.
 \label{eq:Cayley-common-root-compatibility}
\end{equation}
This condition holds for every quotient solution.  Conversely, suppose
that \((\delta,w)\) satisfies the mesh equation below and that each
\(E_k^{\,n}\) is a finite nonzero common root of the two quadratics
\eqref{eq:Cayley-two-quadratics}, with these roots satisfying the
compatibility condition \eqref{eq:Cayley-common-root-compatibility}.
Under the hypotheses of theorem~\ref{thm:Cayley-local-FDCH}, the quotient
variables can then be reconstructed from \((\delta,w,E)\).

\begin{theorem}
\label{thm:Cayley-local-FDCH}
Let \(u\) and \(v\) satisfy the quotient system
\eqref{eq:Cayley-quotient-1}--\eqref{eq:Cayley-nonlinear-spatial} on a
lattice region where the reciprocal variables are defined and the
denominators below are nonzero.  Then the physical variables \((\delta,w)\)
satisfy the mesh equation
\begin{equation}
 \exp\bigl(2b(w_{k+1}^{\,n}-w_k^{\,n})\bigr)
 =\frac{(1+\delta_k^{\,n+1}/2)(1-\delta_k^{\,n}/2)}
 {(1-\delta_k^{\,n+1}/2)(1+\delta_k^{\,n}/2)}.
 \label{eq:Cayley-local-mesh}
\end{equation}
The variable \(E_k^{\,n}\) of \eqref{eq:Cayley-E} is a finite nonzero
common root of the two quadratics \eqref{eq:Cayley-two-quadratics}, and
these roots satisfy the compatibility condition
\eqref{eq:Cayley-common-root-compatibility} on neighbouring cells.
Eliminating the common root gives the momentum equation
\begin{align}
 &\Bigl[
 F_k^{\,n}(\delta_k^{\,n})F_k^{\,n}(\delta_{k-1}^{\,n+1})
 -F_k^{\,n}(-\delta_{k-1}^{\,n})F_k^{\,n}(-\delta_k^{\,n+1})
 \Bigr]^2
 \notag\\
 &={}
 \Bigl\{
 \Lambda\bigl[
 F_k^{\,n}(\delta_k^{\,n})-F_k^{\,n}(-\delta_{k-1}^{\,n})
 \bigr]
 \notag\\
 &\qquad
 +F_k^{\,n}(\delta_k^{\,n})F_k^{\,n}(-\delta_{k-1}^{\,n})
 \bigl[
 F_k^{\,n}(-\delta_k^{\,n+1})
 -F_k^{\,n}(\delta_{k-1}^{\,n+1})
 \bigr]
 \Bigr\}
 \notag\\
 &\quad\times
 \Bigl\{
 \Lambda\bigl[
 F_k^{\,n}(\delta_{k-1}^{\,n+1})
 -F_k^{\,n}(-\delta_k^{\,n+1})
 \bigr]
 \notag\\
 &\qquad
 +F_k^{\,n}(-\delta_k^{\,n+1})
  F_k^{\,n}(\delta_{k-1}^{\,n+1})
 \bigl[
 F_k^{\,n}(-\delta_{k-1}^{\,n})
 -F_k^{\,n}(\delta_k^{\,n})
 \bigr]
 \Bigr\}.
 \label{eq:Cayley-local-momentum}
\end{align}
Conversely, let \(abc(1-a^2c^2)\mu_0\neq0\).  If \((\delta,w)\) satisfies
\eqref{eq:Cayley-local-mesh}, with all mesh intervals in the patch
outside \(\{0,2,-2\}\), and there is a family of finite nonzero common
roots \(E_k^{\,n}\) of \eqref{eq:Cayley-two-quadratics} satisfying
\eqref{eq:Cayley-common-root-compatibility}, then, on any simply connected
lattice patch, quotient variables \(u\) and \(v\) satisfying
\eqref{eq:Cayley-quotient-1}--\eqref{eq:Cayley-nonlinear-spatial}, with
these \(\delta\), \(w\) and \(E\), can be reconstructed.  They are unique
up to the choice of one nonzero value of \(\rho=uv\) and one nonzero
 value of \(u\).
\end{theorem}

The mesh equation \eqref{eq:Cayley-local-mesh} follows directly from
\eqref{eq:Cayley-Y-variables}, since
\(\exp(Y_{k+1}^{\,n}-Y_k^{\,n})=(1+\delta_k^{\,n}/2)/(1-\delta_k^{\,n}/2)\).
It is the fully discrete counterpart of the semi-discrete mesh equation
\eqref{eq:intro-semidiscrete-mesh}.  The momentum equation
\eqref{eq:Cayley-local-momentum} is written on the two links \((k-1,k)\)
and \((k,k+1)\) at the levels \(n\) and \(n+1\), and contains \(w\) only
through \(w_k^{\,n}\).  Neighbouring values of \(w\) are coupled only
through the mesh equation \eqref{eq:Cayley-local-mesh}.  Thus, for given
\(\delta^{\,n}\), the system
\eqref{eq:Cayley-local-mesh}--\eqref{eq:Cayley-local-momentum} provides one
equation per site and one per link for the unknowns \(w_k^{\,n}\) and
\(\delta_k^{\,n+1}\), and these equations are coupled along \(k\).

\begin{remark}
\label{rem:Cayley-elimination-content}
The momentum equation \eqref{eq:Cayley-local-momentum} expresses the
vanishing of the resultant of the two quadratics \eqref{eq:Cayley-two-quadratics}.  For quadratics
\(\alpha E^2+\beta E+\gamma\) and \(\alpha'E^2+\beta'E+\gamma'\), the
resultant condition reads
\((\alpha\gamma'-\alpha'\gamma)^2
=(\alpha\beta'-\alpha'\beta)(\beta\gamma'-\beta'\gamma)\), and
\eqref{eq:Cayley-local-momentum} is this condition for the coefficients in
\eqref{eq:Cayley-two-quadratics}.  It is therefore necessary for a common
root at each site.  The resultant may also vanish when the only finite common
root is \(E=0\), or when the degree drops so that the homogenized
quadratics have a common root at \(E=\infty\).  In particular, if both leading coefficients
\(F_k^{\,n}(\delta_k^{\,n})\) and \(F_k^{\,n}(-\delta_{k-1}^{\,n})\) vanish,
then both sides of this condition vanish and
\eqref{eq:Cayley-local-momentum} holds identically, which is why theorem~\ref{thm:Cayley-local-FDCH}
requires \(E_k^{\,n}\) to be a finite nonzero common root.  On its own,
the momentum equation does not guarantee that a solution of
\eqref{eq:Cayley-local-mesh}--\eqref{eq:Cayley-local-momentum} can be
obtained from a solution of the quotient system, since the common roots must also satisfy the
compatibility condition \eqref{eq:Cayley-common-root-compatibility} on
neighbouring cells.  For this reason theorem~\ref{thm:Cayley-local-FDCH}
retains the two quadratics together with
\eqref{eq:Cayley-common-root-compatibility}.
\end{remark}

The proof of theorem~\ref{thm:Cayley-local-FDCH} is given in
appendix~\ref{app:proof-thm33}.  The direct part is the computation of
\(L_k^{\,n}\) and \(M_k^{\,n}\) above, carried out on the cells \((k,n)\)
and \((k-1,n)\).  For the converse, \(\rho=uv\) and \(u\) are reconstructed from
\((\delta,w,E)\) by the multiplicative recurrences
\begin{gather*}
 \rho_k^{\,n+1}=(E_k^{\,n})^2\rho_k^{\,n},\qquad
 \rho_{k+1}^{\,n}=\frac{P(\delta_k^{\,n})}{\rho_k^{\,n}},\\
 u_k^{\,n+1}=E_k^{\,n}e^{bw_k^{\,n}}u_k^{\,n},\qquad
 u_{k+1}^{\,n}=\frac{\mathcal U_k^{\,n}}{\rho_k^{\,n}}u_k^{\,n},
\end{gather*}
and \(v=\rho/u\).  The compatibility condition
\eqref{eq:Cayley-common-root-compatibility} and the mesh equation
\eqref{eq:Cayley-local-mesh} ensure that these recurrences are consistent
around each elementary cell.

\subsection{Continuum limit}
\label{subsec:time-limit}
In this subsection, \(T\) denotes the continuum limit of the scaled
discrete time \(2bn\), which is the time of the semi-discrete system.  We use the difference and average operators
\((\Delta w)_k\) and \((Mw)_k\), together with the coefficient \(Q_k\),
defined in \eqref{eq:intro-semidiscrete-operators}, evaluated on the
limiting mesh intervals.

We first recall how the semi-discrete system is obtained from its
bilinear form \cite{OhtaMarunoFeng}, since the proof of
proposition~\ref{prop:Cayley-local-limit} follows the same steps.  Put
\(\rho_k=g_kh_k/f_k^2\) and \(\sigma_k=\partial_T\log\rho_k\).  The first
two equations of \eqref{eq:intro-semidiscrete-bilinear} give the
semi-discrete spatial equation, which, together with the definition
\eqref{eq:intro-semidiscrete-reciprocal} of \(\delta_k\), gives
\begin{equation*}
 \rho_{k+1}\rho_k=P(\delta_k),
\end{equation*}
with \(P\) as in \eqref{eq:Cayley-rho-delta}.  Differentiating this
relation and the definition of \(\delta_k\) gives the sum relation and the
mesh equation
\begin{equation*}
 \sigma_{k+1}+\sigma_k=-2(\Delta w)_k,
 \qquad
 \partial_T\delta_k=
 \left(1-\frac{\delta_k^2}{4}\right)(w_{k+1}-w_k),
\end{equation*}
and eliminating \(\partial_S\log(f_{k+1}/f_k)\) from the last two
equations of \eqref{eq:intro-semidiscrete-bilinear} and using the first
two equations gives the difference relation
\begin{equation*}
 \sigma_{k+1}-\sigma_k
 =-\delta_k\bigl((Mw)_k+Q_k\bigr).
\end{equation*}
Combining the sum and difference relations at neighbouring sites
eliminates \(\sigma\) and gives \eqref{eq:intro-semidiscrete-momentum}.  In
the fully discrete case, the relation
\((E_k^{\,n})^2=\rho_k^{\,n+1}/\rho_k^{\,n}\) and the condition
\(E_k^{\,n}\to1\) give \(E_k^{\,n}=1+b\sigma_k+O(b^2)\)
under the smoothness assumptions below.  Differentiating the limiting
identity \(\rho_{k+1}\rho_k=P(\delta_k)\) and using the limiting mesh
equation gives the sum relation for \(\sigma_k\).  Expanding the first
quadratic in \eqref{eq:Cayley-two-quadratics} and using the mesh equation
and the sum relation gives the difference relation at \(k\), and shifting it gives the relation at \(k-1\).

\begin{proposition}
\label{prop:Cayley-local-limit}
Let \(b\to0\) with \(T=2bn\) fixed, and keep \(a\) and \(c\) fixed with
\(ac(1-a^2c^2)\neq0\).  Suppose that \(\delta_k^{\,n}\) and \(w_k^{\,n}\)
satisfy the mesh equation \eqref{eq:Cayley-local-mesh}, with
\(\delta_k^{\,n}\notin\{0,2,-2\}\), and, viewed as functions of \(b\) and
\(T=2bn\), extend smoothly to \(b=0\), with limits
\(\delta_k(T)\) and \(w_k(T)\).  Suppose further that the two quadratics
\eqref{eq:Cayley-two-quadratics} have finite nonzero common roots
\(E_k^{\,n}\) satisfying \eqref{eq:Cayley-common-root-compatibility}, that
the function \(\rho_k^{\,n}\) reconstructed from them as in
theorem~\ref{thm:Cayley-local-FDCH} extends smoothly to \(b=0\) as a
function of \((b,T)\), with a nonzero limit, and that
\(E_k^{\,n}\to1\) as \(b\to0\).  Then \(\delta_k(T)\) and \(w_k(T)\) satisfy
the semi-discrete CH system
\eqref{eq:intro-semidiscrete-momentum}--\eqref{eq:intro-semidiscrete-mesh}.
\end{proposition}

The proof is given in appendix~\ref{app:limits}.
With \(T=2bn\) and \(t_{-1}=0\), one
has
\begin{align*}
 \left(\frac{p_i-c+b}{p_i-c-b}\right)^n
 &=\exp\!\left(\frac{T}{p_i-c}+O(b^2)\right),
 \\
 \left(\frac{p_i+c-b}{p_i+c+b}\right)^n
 &=\exp\!\left(-\frac{T}{p_i+c}+O(b^2)\right).
\end{align*}
Hence the anti-diagonal entry \eqref{eq:anti-diagonal-entry} converges
to the semi-discrete entry \eqref{eq:intro-semidiscrete-entry} on the
slice \(S=0\).  Therefore the Casorati determinants and the tau functions
\(f\), \(g\), \(h\) converge, together with their \(T\)-derivatives, to
those of the semi-discrete CH system.  Hence \(\delta\) converges wherever
the limiting denominator in its definition is nonzero.  With a continuous
local choice of the logarithm, the difference quotient defining
\(w_k^{\,n}\) converges to \(\partial_T\log(g_k/h_k)\), which is \(w_k\) in
\eqref{eq:intro-semidiscrete-reciprocal}, wherever the limiting \(g_k\) and
\(h_k\) are nonzero.
Furthermore, as shown in \cite{OhtaMarunoFeng}, the CH equation
\eqref{eq:CH} is recovered in the spatial continuum limit of the
semi-discrete CH system
\eqref{eq:intro-semidiscrete-momentum}--\eqref{eq:intro-semidiscrete-mesh}.

\section{Conclusion}
\label{sec:conclusion}

We have constructed a fully discrete CH system with a self-adaptive moving
mesh.  It arises by reduction from the fully discrete 2DTL hierarchy with a
pair of opposite Miwa shifts and therefore inherits the integrable
structure of the hierarchy.  It admits Casorati determinant
\(N\)-soliton solutions.  We proved the three bilinear equations on the
anti-diagonal directly, using a three-term Pl\"ucker relation and two
six-term identities obtained by Laplace expansion.

A discrete reciprocal transformation gives a mesh equation and a momentum
relation for the mesh intervals and the dependent variable.  After
clearing denominators, the momentum relation is polynomial of degree at
most two in each of the four mesh intervals in its stencil.  Where the reciprocal transformation is defined, every quotient
solution gives a solution of this physical system supplemented by the
auxiliary common root \(E_k^{\,n}\) and its compatibility condition on
neighbouring cells, and for \(\mu_0\neq0\) the converse holds locally.
Under the assumptions of section~\ref{subsec:time-limit}, the
time-continuum limit on the branch \(E_k^{\,n}\to1\) gives the self-adaptive
semi-discrete CH system, and the subsequent spatial limit gives the CH
equation \cite{OhtaMarunoFeng}.  The Casorati determinant solutions
converge in the time-continuum limit. 

A Lax pair for the fully discrete CH system will be presented in a
separate paper.
The singular peakon limit \(c\to\infty\), that is, \(\kappa\to0\)
\cite{MatsunoPeakonLimit}, with the corresponding scaling of the soliton
parameters, also remains to be studied, as does its relation to the
multipeakon dynamics of \cite{BealsSattingerSzmigielski} and to the
integrable time discretizations of the peakon flow
\cite{SurisPeakon,WatanabeIwasakiTsujimoto}.

\ack{The authors have no conflicts of interest to
declare.

During the preparation of this work, the authors used large language
models from OpenAI (GPT models, via Codex) and Anthropic (Claude models),
mainly to assist with the
development of symbolic computation programs for Python,
REDUCE, and Mathematica, and to check the English text for
typographical errors. After using these tools, the authors
reviewed and edited the content as needed and take full responsibility for
the publication.}

\funding{This work was partially supported by JSPS KAKENHI Grant Numbers
JP22K03441, JP23K22407 and JP26K06919, and by Waseda University Grants for
Special Research Projects.}

\data{All data that support the findings of this study are included
within the article.  
}

\appendix
\renewcommand{\theequation}{\thesection.\arabic{equation}}

\section{Proof of theorem~\ref{thm:direct-Casoratian-bilinear}}
\label{app:proof-thm22}

\subsection{Casorati determinant and Laplace expansions}

Absorb \(t_{-1}\) into \(A_i,B_i\) and put
\begin{align*}
 W(z)&=(1-az)^{-k}(1+az)^{-\bar k}
 (1-b_1z)^{-n_1}(1-b_2z)^{-n_2}(1-dz)^{-s_1}(1+dz)^{-s_2},\\
 \Phi_i^{(m)}&=A_i p_i^m W(p_i)+B_i\tilde p_i^m W(\tilde p_i),
 \qquad \tau=|0,\ldots,N-1|.
\end{align*}
Here \(|m_1,\ldots,m_N|\) is the determinant of the indicated columns
\(\Phi^{(m)}\), and \(m_{y+1}\) is column \(m\) shifted in direction \(y\)
\cite{FreemanNimmo}.  Subtracting adjacent columns using
\(m_{y+1}-m=\alpha_y(m+1)_{y+1}\), where \(\alpha_y\) is the parameter
of the shift, gives, for example,
\begin{align*}
 &\tau(k+1)=|0,\ldots,N-2,(N-1)_{k+1}|,\\
 &a\tau(k+1)=|0,\ldots,N-2,(N-2)_{k+1}|,\\
 &(a-d)\tau(k+1,s_1+1)
 =|0,\ldots,N-3,(N-2)_{s_1+1},(N-2)_{k+1}|,\\
 &(a-b_1)(a-d)(b_1-d)\tau(k+1,n_1+1,s_1+1)\\
 &\qquad{}=|0,\ldots,N-4,(N-3)_{s_1+1},(N-3)_{n_1+1},(N-3)_{k+1}|.
\end{align*}
Unshifted arguments are suppressed. The last line uses \(N\geq3\),
with an empty initial column block for \(N=3\).

\begin{lemma}
\label{lem:plucker}
For \(N\geq2\), let \(C\) be a block of \(N-2\) columns.  Then
\begin{equation}
 |C,\xi,\eta|\,|C,\zeta,\omega|
 -|C,\xi,\zeta|\,|C,\eta,\omega|
 +|C,\xi,\omega|\,|C,\eta,\zeta|=0.
 \label{eq:plucker-three-term}
\end{equation}
\end{lemma}
This follows by expanding
\(\left|\begin{smallmatrix}
 C&0&\xi&\eta&\zeta&\omega\\
 0&C&\xi&\eta&\zeta&\omega
 \end{smallmatrix}\right|=0\)
along the first \(N\) rows.  Taking \(C=(0,\ldots,N-3)\) and
\((\xi,\eta,\zeta,\omega)=(N-2,(N-2)_{s_1+1},(N-2)_{s_2+1},(N-2)_{k+1})\)
gives
\begin{align*}
 &(a-d)\tau(k+1,s_1+1)\tau(s_2+1)
 +(a+d)\tau(s_1+1)\tau(k+1,s_2+1)\\
 &\qquad{}-2a\tau(k+1)\tau(s_1+1,s_2+1)=0.
\end{align*}

For \(N\geq3\) put \(C_i=(0,\ldots,N-4,(N-3)_{n_i+1})\)
for \(i=1,2\), and take
\[
 (\xi,\eta,\zeta,\omega)
 =(N-3,(N-3)_{s_1+1},(N-3)_{s_2+1},(N-3)_{k+1}).
\]
The time-dependent identities come from
\[
 \left|\begin{array}{cc|cccc}
 C_1&0&\xi&\eta&\zeta&\omega\\
 0&C_2&\xi&\eta&\zeta&\omega
 \end{array}\right|=0
\]
and the same determinant with \((k,a)\) replaced by \((\bar k,-a)\).
Adding each unshifted column of \(C_2\) to the corresponding column
of \(C_1\) gives \(N-3\) columns with equal upper and lower halves.
Together with the four shared columns, they are linearly dependent.

\subsection{CH reduction}
\label{app:direct-specialization}

For \(\tilde p_i=-p_i\), put
\begin{equation}
 \mathcal Q_a=\prod_i(1-a^2p_i^2)^{-1},\qquad
 \mathcal Q_d=\prod_i(1-d^2p_i^2)^{-1}.
 \label{eq:direct-diagonal-gauges}
\end{equation}
Then \(\tau(\bar k+1)=\mathcal Q_a\tau(k-1)\) and
\(\tau(s_2+1)=\mathcal Q_d\tau(s_1-1)\).
On \((\bar k,n_1,n_2,s_2)=(0,n,-n,0)\), take \(s_1=-j\).  At
\(d=1/c\), \(b_1=1/(c+b)\), \(b_2=1/(c-b)\), the unit-triangular
column change from \(z^m\) to \((z-c)^m\) gives
\[
 \tau_j^{\,n}(k)=(-c)^{Nj}\left(\frac{c-b}{c+b}\right)^{Nn}
 \tau(k,0,n,-n,-j,0).
\]
The gauge factors cancel in the bilinear identities, so we write the
tau products directly in the normalized notation and specialize the
coefficients at the end.
Cancelling \(\mathcal Q_d\) in the spatial identity yields
\begin{align*}
 &(a+d)\tau_{j+1}^{\,n}(k+1)\tau_{j-1}^{\,n}(k)
 +(a-d)\tau_{j+1}^{\,n}(k)\tau_{j-1}^{\,n}(k+1)\\
 &\qquad{}-2a\tau_j^{\,n}(k+1)\tau_j^{\,n}(k)=0.
\end{align*}

Expand the time determinant along the upper \(N\) rows, translate
\(n_2\) back by one, and cancel \(d\mathcal Q_d\).
The six terms on the same slice are \(L_-=0\), where
\begin{align*}
 L_-={}&b_2(a+d)(a-b_1)(d+b_1)(d-b_2)
 \tau_{j+1}^{\,n+1}(k+1)\tau_{j-1}^{\,n}(k)\\
 &+b_2(a-d)(a-b_1)(d-b_1)(d+b_2)
 \tau_{j-1}^{\,n+1}(k+1)\tau_{j+1}^{\,n}(k)\\
 &+b_1(a+d)(a-b_2)(d-b_1)(d+b_2)
 \tau_{j-1}^{\,n+1}(k)\tau_{j+1}^{\,n}(k+1)\\
 &+b_1(a-d)(a-b_2)(d+b_1)(d-b_2)
 \tau_{j+1}^{\,n+1}(k)\tau_{j-1}^{\,n}(k+1)\\
 &-2ab_2(a-b_2)(d-b_1)(d+b_1)
 \tau_j^{\,n+1}(k)\tau_j^{\,n}(k+1)\\
 &-2ab_1(a-b_1)(d-b_2)(d+b_2)
 \tau_j^{\,n+1}(k+1)\tau_j^{\,n}(k).
\end{align*}
The companion \(L_+=0\) is obtained by sending \(a\) to \(-a\) and
interchanging \(k\) and \(k+1\) in the tau products.  This uses
\(\tau(\bar k+1)=\mathcal Q_a\tau(k-1)\) followed by a forward
\(k\)-shift.  The two four-term identities are the combinations
\begin{align*}
 b_2(a+b_1)L_--b_1(a-b_2)L_+ &=0,\\
 b_1(a+b_2)L_--b_2(a-b_1)L_+ &=0.
\end{align*}

With the parameter values above, multiply the spatial identity by
\(c\) to obtain \eqref{eq:direct-main-spatial}. Normalize the two
four-term identities so that \(\tau_j^{\,n+1}(k)\tau_j^{\,n}(k+1)\)
has coefficient \(-1\). Substitution gives \(\nu_0,\nu_1,\nu_2\) in the first identity
and \(\mu_0,\mu_1,\mu_2\) in the second, as in
\eqref{eq:Cayley-coefficients}, yielding
\eqref{eq:direct-main-bilinear-2} and \eqref{eq:direct-main-bilinear-1}.

For \(N=1,2\), descend from \(N=3\) by appending a row
\(p_N=R\), \((A_N,B_N)=(1,0)\) to data of size \(N-1\).
Divide that row by its plane-wave factor times \(R^{N-1}\) before taking
\(R\to\infty\).  The row tends to \((0,\ldots,0,1)\), and the removed
factor cancels from the identities because it is separable in \(j,k,n\).
The identities extend by continuity to the stated domain.
\hfill\qedsymbol

\section{Proofs for section~\ref{subsec:2DTL}}
\label{app:proofs-sec2}

\begin{proof}[Proof of lemma~\ref{lem:parent-2DTL}]
Use the column notation of appendix~\ref{app:proof-thm22} with
\(\Psi^{(m)}\) in place of \(\Phi^{(m)}\). For \(N=1\) the identities
follow from \eqref{eq:parent-dispersion} by substitution.
For \(N\geq2\), set \(P=1-ac\) and use
\eqref{eq:plucker-three-term} with
\[
 C=(j+1,\ldots,j+N-2),\quad
 (\xi,\eta,\zeta,\omega)=(j,j+N-1,j_{l+1},(j+N-1)_{k+1}).
\]
The \(k\)-shifts are eliminated from the left and the \(l\)-shifts
from the right using \eqref{eq:parent-dispersion}. The six minors are
\begin{align*}
 |C,\xi,\eta|&=(-1)^{N-2}\tau_j^{\,l}(k),
 &|C,\xi,\omega|&=(-1)^{N-2}P^{N-1}\tau_j^{\,l}(k+1),\\
 |C,\xi,\zeta|&=-b\,\tau_{j-1}^{\,l+1}(k),
 &|C,\eta,\zeta|&=(-1)^{N-1}\tau_j^{\,l+1}(k),\\
 |C,\eta,\omega|&=aP^{N-2}\tau_{j+1}^{\,l}(k+1),
 &|C,\zeta,\omega|&=(-1)^{N-2}(P-ab)P^{N-2}\tau_j^{\,l+1}(k+1).
\end{align*}
For the mixed minor use
\((P-ab)j_{k+1,l+1}=j_{l+1}+a(j+1)_{k+1}\).
Substitution into \eqref{eq:plucker-three-term} gives
\eqref{eq:parent-2DTL-k}. Replacing \((k,a)\) by \((\bar k,-a)\)
gives \eqref{eq:parent-2DTL-kbar}, and \(b\mapsto-b\) gives the
\(r\)-identities.

For the continuous flow, write \(\partial=\partial_{t_{-1}}\).
Since \(\partial m=m-1\), only the first column contributes to
\(\partial\tau_j^{\,l}(k)\). Replace \(\zeta\) by \(j-1\) in the
same Pl\"ucker relation. The three minors containing \(\zeta\) become
\begin{align*}
 |C,\xi,\zeta|&=-\tau_{j-1}^{\,l}(k),\\
 |C,\eta,\zeta|&=(-1)^{N-1}\partial\tau_j^{\,l}(k),\\
 |C,\zeta,\omega|&=(-1)^{N-2}P^{N-2}
 \bigl[P\,\partial\tau_j^{\,l}(k+1)-a\tau_j^{\,l}(k+1)\bigr].
\end{align*}
In the last line the \(k\)-relation rewrites \(j-1\) in terms of
\((j-1)_{k+1}\) and \(j_{k+1}\) after eliminating the other unshifted
columns. Substitution gives \eqref{eq:parent-2DTL-kt}, and
\((k,a)\mapsto(\bar k,-a)\) gives \eqref{eq:parent-2DTL-kbart}.
The identities extend by continuity wherever their expressions are defined.
\end{proof}

\begin{proof}[Proof of lemma~\ref{lem:spatial-reduction}]
The reduced entries satisfy the same \(k,\bar k,t_{-1}\) dispersion
relations, so the continuous identities apply at \(j=0\).
Equation \eqref{eq:parent-2DTL-kt} gives
\eqref{eq:spatial-continuous-1-short}. In
\eqref{eq:parent-2DTL-kbart}, replace the forward \(\bar k\)-shift by
the backward \(k\)-shift and cancel the factor \(\mathcal Q_a\) of
\eqref{eq:direct-diagonal-gauges}, which is independent of \(t_{-1}\).
Translate \(k\mapsto k+1\) and use the antisymmetry of \(D_{t_{-1}}\)
to obtain \eqref{eq:spatial-continuous-2-short}. Multiplying
\eqref{eq:spatial-continuous-1-short} by \(1+ac\) and subtracting
\(1-ac\) times \eqref{eq:spatial-continuous-2-short} gives
\eqref{eq:spatial-reduction}.
\end{proof}

\begin{proof}[Proof of proposition~\ref{prop:two-miwa-limit-short}]
Use \(f_k^{l,r}=\tau_0^{l,r}(k)\), \(g_k^{l,r}=\tau_1^{l,r}(k)\)
and \(h_k^{l,r}=\tau_{-1}^{l,r}(k)\). The reduced entries obey
\eqref{eq:parent-dispersion}, so
\eqref{eq:parent-2DTL-k} gives the first identity below. In
\eqref{eq:parent-2DTL-kbar}, replace the \(\bar k\)-shift by a backward
\(k\)-shift, translate \(k\mapsto k+1\), and divide by
\(-(1-\bar\gamma_l)\) to obtain the second. The \(r\)-identities
follow with \(b\mapsto-b\):
\begin{align}
 &(1-\gamma_1^{(l)})f_{k+1}^{l+1,r}f_k^{l,r}
 -f_{k+1}^{l,r}f_k^{l+1,r}
 +\gamma_1^{(l)}g_{k+1}^{l,r}h_k^{l+1,r}=0,
 \notag\\
 &(1-\gamma_2^{(l)})f_{k+1}^{l+1,r}f_k^{l,r}
 -f_{k+1}^{l,r}f_k^{l+1,r}
 +\gamma_2^{(l)}g_k^{l,r}h_{k+1}^{l+1,r}=0,
 \notag\\
 &(1-\gamma_1^{(r)})f_{k+1}^{l,r+1}f_k^{l,r}
 -f_{k+1}^{l,r}f_k^{l,r+1}
 +\gamma_1^{(r)}g_{k+1}^{l,r}h_k^{l,r+1}=0,
 \notag\\
 &(1-\gamma_2^{(r)})f_{k+1}^{l,r+1}f_k^{l,r}
 -f_{k+1}^{l,r}f_k^{l,r+1}
 +\gamma_2^{(r)}g_k^{l,r}h_{k+1}^{l,r+1}=0,
 \label{eq:two-miwa-four-identities-short}
\end{align}
where
\[
 \gamma_1^{(l)}=\frac{ab}{1-ac},\qquad
 \gamma_2^{(l)}=\frac{-\bar\gamma_l}{1-\bar\gamma_l}
               =\frac{ab}{1+ac+ab},\qquad
 \gamma_i^{(r)}=\left.\gamma_i^{(l)}\right|_{b\mapsto-b}.
\]

Under \eqref{eq:two-miwa-scaling-short}, the \(l\)- and \(r\)-shifts act as
\(1\pm b\partial_T+\tfrac12 b^2(\partial_T^2+\partial_S)+O(b^3)\),
respectively. The tau functions at fixed \((T,S)\) are even in \(b\)
under \(b\mapsto-b,\ l\leftrightarrow r\). Since the constant terms of
\eqref{eq:two-miwa-four-identities-short} cancel identically, the
coefficients through order \(b^2\) can be computed with the limiting
\(f,g,h\). Set \(\alpha_\pm=a/(1\pm ac)\).
Let \(R_i\) be the left-hand side of the \(i\)th \(l\)-identity and
write \([b^m]R_i\) for its coefficient of \(b^m\). The first-order
coefficients are
\begin{align*}
 E_1=[b]R_1&=D_T f_{k+1}\cdot f_k-\alpha_-(f_{k+1}f_k-g_{k+1}h_k),\\
 E_2=[b]R_2&=D_T f_{k+1}\cdot f_k-\alpha_+(f_{k+1}f_k-g_kh_{k+1}).
\end{align*}
Using \(\gamma_1^{(l)}=b\alpha_-\) and
\(\gamma_2^{(l)}=b\alpha_+-b^2\alpha_+^2+O(b^3)\) gives
\begin{align*}
 2[b^2]R_1-\partial_T E_1
 &= (D_S-\alpha_-D_T)f_{k+1}\cdot f_k-\alpha_-D_Tg_{k+1}\cdot h_k,\\
 2[b^2]R_2-\partial_T E_2+2\alpha_+E_2
 &= (D_S+\alpha_+D_T)f_{k+1}\cdot f_k-\alpha_+D_Tg_k\cdot h_{k+1}.
\end{align*}
Thus the first-order terms give the first two equations of
\eqref{eq:intro-semidiscrete-bilinear}. The second-order terms,
with \(E_i=\partial_T E_i=0\), give the last two.
\end{proof}

\section{Propagation formula and proof of theorem~\ref{thm:Cayley-local-FDCH}}
\label{app:proof-thm33}

\subsection{Spatial propagation at the new time level}

After eliminating \(\Gamma_k^{\,n}\), the quotient equations give a
recurrence in \(k\) for the variables at time \(n+1\).  Suppose that
\(u_k^{\,n}\) and \(v_k^{\,n}\) are known and put
\[
 \widehat u_k=u_k^{\,n+1},\qquad \widehat v_k=v_k^{\,n+1}.
\]
The shifted spatial constraint is
\[
 (1+ac)\widehat u_{k+1}\widehat v_k-(1-ac)\widehat u_k\widehat v_{k+1}=2ac.
\]
Together with \eqref{eq:Cayley-nonlinear-uv}, it determines
\((\widehat u_{k+1},\widehat v_{k+1})\) from \((\widehat u_k,\widehat v_k)\), provided that the relevant
denominators do not vanish.  With \(L_k^{\,n}\) and \(M_k^{\,n}\) as in
\eqref{eq:Cayley-nonlinear-uv}, put
\begin{align*}
 L_k&=L_k^{\,n}
 =1-\mu_1u_{k+1}^{\,n}\widehat v_k-\mu_2\widehat u_kv_{k+1}^{\,n},\\
 D_k&=\nu_2u_k^{\,n}
 +\frac{(1-ac)\nu_1v_k^{\,n}\widehat u_k}{(1+ac)\widehat v_k}.
\end{align*}
Assuming \(\mu_0L_k\widehat v_kD_k\neq0\), direct elimination gives
\begin{align}
 \widehat v_{k+1}
 &=
 \frac{\mu_0/L_k-\nu_0
 -2ac\,\nu_1v_k^{\,n}/((1+ac)\widehat v_k)}{D_k},
 \notag\\
 \widehat u_{k+1}
 &=
 \frac{2ac+(1-ac)\widehat u_k\widehat v_{k+1}}{(1+ac)\widehat v_k}.
 \label{eq:Cayley-local-uv-propagation}
\end{align}
Indeed, the second formula is the shifted spatial constraint solved for
\(\widehat u_{k+1}\).  Substituting it into \(M_k^{\,n}\) makes
\(M_k^{\,n}\) linear in \(\widehat v_{k+1}\), and the first formula is the
solution of \(L_kM_k^{\,n}=\mu_0\).  The auxiliary
field \(\Gamma\) is then recovered by
\eqref{eq:Cayley-Gamma-recovery}, and both quotient equations are
satisfied.  Thus, once the values \(\widehat u_{k_0}\) and \(\widehat v_{k_0}\) at one
site of the new time level are prescribed, the quotient equations
determine a local propagation in \(k\).  They do not define a
single-valued explicit update from the data at time \(n\) alone.  An
additional condition, such as boundary data, periodicity, or the Casorati
determinant data, is required to fix these two values.

\subsection{Proof of theorem~\ref{thm:Cayley-local-FDCH}}

\begin{proof}[Proof of theorem~\ref{thm:Cayley-local-FDCH}]
The proof has four steps.  We derive the mesh equation and express the
first factor of \eqref{eq:Cayley-nonlinear-uv} through the auxiliary
variable \(E_k^{\,n}\), reduce the system to two quadratic equations,
eliminate their common root, and reconstruct the quotient variables
locally.

\noindent\emph{Step 1. Mesh equation and auxiliary variable.}
Taking the ratio of \eqref{eq:Cayley-phi-delta} at the two time
levels and using the definition of \(w_k^{\,n}\) gives
\eqref{eq:Cayley-local-mesh}.  Recall the auxiliary variable
\(E_k^{\,n}\) and the spatial products \(\mathcal U_k^{\,n}\),
\(\mathcal V_k^{\,n}\) of \eqref{eq:Cayley-E} and
\eqref{eq:Cayley-spatial-products}.  By \eqref{eq:Cayley-E},
\begin{align*}
 \frac{u_k^{\,n+1}}{u_k^{\,n}}
 =E_k^{\,n}e^{bw_k^{\,n}},\qquad 
 \frac{v_k^{\,n+1}}{v_k^{\,n}}
 =E_k^{\,n}e^{-bw_k^{\,n}},
\end{align*}
so the first factor in \eqref{eq:Cayley-nonlinear-uv} is
\[
 1-E_k^{\,n}\left(
 \mu_1e^{-bw_k^{\,n}}\mathcal U_k^{\,n}
 +\mu_2e^{bw_k^{\,n}}\mathcal V_k^{\,n}\right).
\]
The explicit coefficients \eqref{eq:Cayley-coefficients} give
\begin{equation}
 \mu_1e^{-bw_k^{\,n}}\mathcal U_k^{\,n}
 +\mu_2e^{bw_k^{\,n}}\mathcal V_k^{\,n}
 =F_k^{\,n}(\delta_k^{\,n}).
 \label{eq:Cayley-F-first-factor}
\end{equation}
Combining the definition \eqref{eq:Cayley-C} with the mesh equation
gives the equivalent form
\begin{equation}
 C_k^{\,n}=
 e^{-b(w_{k+1}^{\,n}-w_k^{\,n})}
 \frac{\delta_k^{\,n}(1+\delta_k^{\,n+1}/2)}
      {\delta_k^{\,n+1}(1+\delta_k^{\,n}/2)}.
 \label{eq:Cayley-E-product-two-forms}
\end{equation}
The compatibility condition \eqref{eq:Cayley-common-root-compatibility}
was derived above from the temporal ratio of \(\mathcal V\).  It is also
consistent with the mesh equation.  Indeed, from the temporal ratios above,
\[
 \frac{\mathcal U_k^{\,n+1}}{\mathcal U_k^{\,n}}
 =E_k^{\,n}E_{k+1}^{\,n}
  e^{b(w_{k+1}^{\,n}-w_k^{\,n})},
\]
whereas the explicit expression in
\eqref{eq:Cayley-spatial-products} gives
\[
 \frac{\mathcal U_k^{\,n+1}}{\mathcal U_k^{\,n}}
 =\frac{\delta_k^{\,n}(1+\delta_k^{\,n+1}/2)}
       {\delta_k^{\,n+1}(1+\delta_k^{\,n}/2)}.
\]
Comparison with \eqref{eq:Cayley-E-product-two-forms} therefore yields
\[
 E_k^{\,n}E_{k+1}^{\,n}=C_k^{\,n}.
\]

To write both factors of \eqref{eq:Cayley-nonlinear-uv} on the cells
\((k,n)\) and \((k-1,n)\) in terms of the single function
\(F_k^{\,n}\), which depends on \(w\) only through \(w_k^{\,n}\), we use
the four coefficient identities
\begin{align}
 \mu_1e^{-bw_k^{\,n}}\mathcal U_k^{\,n}
 +\mu_2e^{bw_k^{\,n}}\mathcal V_k^{\,n}
 &=F_k^{\,n}(\delta_k^{\,n}),\notag\\
 -\frac{C_k^{\,n}}{\nu_0}
 \left(
 \nu_1e^{bw_{k+1}^{\,n}}\mathcal U_k^{\,n}
 +\nu_2e^{-bw_{k+1}^{\,n}}\mathcal V_k^{\,n}
 \right)
 &=F_k^{\,n}(-\delta_k^{\,n+1}),\notag\\
 \frac{1}{\nu_0}\left(
 \nu_1e^{bw_k^{\,n}}\mathcal U_{k-1}^{\,n}
 +\nu_2e^{-bw_k^{\,n}}\mathcal V_{k-1}^{\,n}\right)
 &=-F_k^{\,n}(-\delta_{k-1}^{\,n}),\notag\\
 C_{k-1}^{\,n}\left(
 \mu_1e^{-bw_{k-1}^{\,n}}\mathcal U_{k-1}^{\,n}
 +\mu_2e^{bw_{k-1}^{\,n}}\mathcal V_{k-1}^{\,n}\right)
 &=F_k^{\,n}(\delta_{k-1}^{\,n+1}).
 \label{eq:Cayley-four-F-identities}
\end{align}
We verify the four identities directly.  From \eqref{eq:Cayley-coefficients} and
\eqref{eq:Cayley-spatial-products},
\begin{align*}
 \mu_1\mathcal U_k^{\,n}
 &=\frac{a^2b(2c-b)}{1-a^2c^2}
   \frac{1+\delta_k^{\,n}/2}{\delta_k^{\,n}},&
 \mu_2\mathcal V_k^{\,n}
 &=\frac{a^2b(2c+b)}{1-a^2c^2}
   \frac{1-\delta_k^{\,n}/2}{\delta_k^{\,n}},\\
 \frac{\nu_1}{\nu_0}\mathcal U_k^{\,n}
 &=\frac{a^2b(2c+b)}{1-a^2c^2}
   \frac{1+\delta_k^{\,n}/2}{\delta_k^{\,n}},&
 \frac{\nu_2}{\nu_0}\mathcal V_k^{\,n}
 &=\frac{a^2b(2c-b)}{1-a^2c^2}
   \frac{1-\delta_k^{\,n}/2}{\delta_k^{\,n}}.
\end{align*}
The first line proves the first identity, which is
\eqref{eq:Cayley-F-first-factor}.  In the
second identity, use \eqref{eq:Cayley-E-product-two-forms} for
the \(\nu_1\)-term and the definition \eqref{eq:Cayley-C} for the
\(\nu_2\)-term.  The factors
\(1\pm\delta_k^{\,n}/2\) cancel, and both occurrences of
\(w_{k+1}^{\,n}\) reduce to \(w_k^{\,n}\).  After the overall minus
sign is included, the result is
\(F_k^{\,n}(-\delta_k^{\,n+1})\).  The third identity follows
directly from the second line above with \(k\) replaced by \(k-1\),
where rewriting the denominator as \(-\delta_{k-1}^{\,n}\) accounts for
its minus sign.  Finally, apply the first identity at \(k-1\) and multiply its \(\mu_1\)- and
\(\mu_2\)-summands by the forms \eqref{eq:Cayley-E-product-two-forms}
and \eqref{eq:Cayley-C} of \(C_{k-1}^{\,n}\), respectively.  The factors involving \(w_{k-1}^{\,n}\) and
\(\delta_{k-1}^{\,n}\) cancel term by term, leaving
\(F_k^{\,n}(\delta_{k-1}^{\,n+1})\).  This establishes the four identities in \eqref{eq:Cayley-four-F-identities}.

\medskip
\noindent\emph{Step 2. The two quadratic equations.}
By the temporal ratios of step~1, the first two identities in
\eqref{eq:Cayley-four-F-identities} and
\(E_{k+1}^{\,n}=C_k^{\,n}/E_k^{\,n}\), equation
\eqref{eq:Cayley-nonlinear-uv} on the cell \((k,n)\) becomes
\begin{equation}
 \left\{1-E_k^{\,n}F_k^{\,n}(\delta_k^{\,n})\right\}
 \nu_0\left\{
 1-\frac{F_k^{\,n}(-\delta_k^{\,n+1})}{E_k^{\,n}}
 \right\}
 =\mu_0.
 \label{eq:Cayley-factorized-quadratic-right}
\end{equation}
After multiplication by \(E_k^{\,n}/\nu_0\) and rearrangement, using
\(\Lambda=\mu_0/\nu_0-1\), this gives the first quadratic in
\eqref{eq:Cayley-two-quadratics}, with \(E=E_k^{\,n}\).

To obtain the second quadratic, apply the same calculation to the
cell \((k-1,n)\) and eliminate \(E_{k-1}^{\,n}\) from
\(C_{k-1}^{\,n}=E_{k-1}^{\,n}E_k^{\,n}\).  Here the roles of the
two factors are interchanged: \(L_{k-1}^{\,n}\) now contains
\(1/E_k^{\,n}\) and \(M_{k-1}^{\,n}\) contains \(E_k^{\,n}\).  The third and fourth identities in
\eqref{eq:Cayley-four-F-identities} express the two factors on the cell \((k-1,n)\) in terms of
\(F_k^{\,n}\), so that they depend on \(w_k^{\,n}\).  Using them together
with \(E_{k-1}^{\,n}/C_{k-1}^{\,n}=1/E_k^{\,n}\) gives
\begin{align*}
 L_{k-1}^{\,n}&=1-\frac{F_k^{\,n}(\delta_{k-1}^{\,n+1})}{E_k^{\,n}},
 &
 M_{k-1}^{\,n}&=\nu_0\Bigl\{1-E_k^{\,n}
 F_k^{\,n}(-\delta_{k-1}^{\,n})\Bigr\},
\end{align*}
so that \(L_{k-1}^{\,n}M_{k-1}^{\,n}=\mu_0\) becomes, after
multiplication by \(E_k^{\,n}/\nu_0\), the second quadratic in
\eqref{eq:Cayley-two-quadratics}.  Hence \(E_k^{\,n}\) is a common
root of \eqref{eq:Cayley-two-quadratics}.  Every quotient solution
therefore determines a family of common roots satisfying the
compatibility condition \eqref{eq:Cayley-common-root-compatibility}.

\medskip
\noindent\emph{Step 3. Elimination of the common root.}
Consider two quadratic equations
\[
 \alpha E^2+\beta E+\gamma=0,
 \qquad
 \alpha' E^2+\beta' E+\gamma'=0
\]
with a common root \(E\).  Define
\[
 \mathfrak A=\alpha\gamma'-\gamma\alpha',
 \qquad
 \mathfrak B=\alpha\beta'-\beta\alpha',
 \qquad
 \mathfrak C=\beta\gamma'-\gamma\beta'.
\]
Multiplying the second quadratic by \(\alpha\), the first by
\(\alpha'\), and subtracting gives
\[
 \mathfrak BE+\mathfrak A=0.
\]
Similarly, multiplying the second quadratic by \(\beta\), the first by
\(\beta'\), and subtracting gives
\[
 \mathfrak C=\mathfrak BE^2.
\]
Multiplying the last relation by \(\mathfrak B\) and using
\(\mathfrak BE=-\mathfrak A\) gives
\begin{equation}
 \mathfrak A^2=\mathfrak B\mathfrak C.
 \label{eq:elementary-common-root-identity}
\end{equation}
If \(\mathfrak B=0\), the two preceding relations give
\(\mathfrak A=\mathfrak C=0\), so the same identity still holds.
The difference \(\mathfrak A^2-\mathfrak B\mathfrak C\) is the resultant
of the two quadratics, so \eqref{eq:elementary-common-root-identity} is
the corresponding resultant condition.  If both leading coefficients
vanish, however, this resultant condition holds identically and need not
imply the existence of a finite common root.  When \(\mathfrak B\neq0\), the
common root is \(E=-\mathfrak A/\mathfrak B\).  If \(\mathfrak B=0\) and one
of the leading coefficients is nonzero, the relations
\(\mathfrak A=\mathfrak B=0\) show that the two quadratics are
proportional.

For the two quadratics in \eqref{eq:Cayley-two-quadratics}, the three
quantities in \eqref{eq:elementary-common-root-identity} are
\begin{align*}
 \mathfrak A&=F_k^{\,n}(\delta_k^{\,n})F_k^{\,n}(\delta_{k-1}^{\,n+1})
  -F_k^{\,n}(-\delta_k^{\,n+1})F_k^{\,n}(-\delta_{k-1}^{\,n}),\\
 \mathfrak B&=\Lambda\!\left[
 F_k^{\,n}(\delta_k^{\,n})-F_k^{\,n}(-\delta_{k-1}^{\,n})\right]\\
 &\quad+F_k^{\,n}(\delta_k^{\,n})F_k^{\,n}(-\delta_{k-1}^{\,n})
 \left[F_k^{\,n}(-\delta_k^{\,n+1})
       -F_k^{\,n}(\delta_{k-1}^{\,n+1})\right],\\
 \mathfrak C&=\Lambda\!\left[
 F_k^{\,n}(\delta_{k-1}^{\,n+1})
       -F_k^{\,n}(-\delta_k^{\,n+1})\right]\\
 &\quad+F_k^{\,n}(-\delta_k^{\,n+1})
 F_k^{\,n}(\delta_{k-1}^{\,n+1})
 \left[F_k^{\,n}(-\delta_{k-1}^{\,n})
       -F_k^{\,n}(\delta_k^{\,n})\right].
\end{align*}
Therefore \(\mathfrak A^2=\mathfrak B\mathfrak C\) is
\eqref{eq:Cayley-local-momentum}.

\medskip
\noindent\emph{Step 4. Converse local reconstruction.}
Under the hypotheses of the converse, we reconstruct the quotient
variables by multiplicative recurrences.

First choose a nonzero value of \(\rho\) at a reference site of a simply
connected lattice patch and propagate it by
\begin{equation}
 \rho_k^{\,n+1}=(E_k^{\,n})^2\rho_k^{\,n},
 \qquad
 \rho_{k+1}^{\,n}=\frac{P(\delta_k^{\,n})}{\rho_k^{\,n}}.
 \label{eq:Cayley-rho-reconstruction}
\end{equation}
A direct substitution of \eqref{eq:Cayley-C} and the mesh equation
\eqref{eq:Cayley-local-mesh} gives
\begin{equation}
 (C_k^{\,n})^2=
 \frac{P(\delta_k^{\,n+1})}{P(\delta_k^{\,n})}.
 \label{eq:Cayley-C-square}
\end{equation}
Together with
\(C_k^{\,n}=E_k^{\,n}E_{k+1}^{\,n}\), this shows that the two
recurrences in \eqref{eq:Cayley-rho-reconstruction} give the same value
of \(\rho_{k+1}^{\,n+1}\) around every elementary cell, namely
\[
 \frac{(E_{k+1}^{\,n})^2P(\delta_k^{\,n})}{\rho_k^{\,n}}
 =\frac{P(\delta_k^{\,n+1})}{(E_k^{\,n})^2\rho_k^{\,n}}.
\]
Hence \(\rho\) is well defined locally, and it remains finite and
nonzero because \(E_k^{\,n}\neq0\) and \(P(\delta)\) is finite and
nonzero on the stated mesh domain.

Since \(u\) and \(v\) are not yet available, define
\(\mathcal U_k^{\,n}\) and \(\mathcal V_k^{\,n}\) by the right-hand sides of
\eqref{eq:Cayley-spatial-products},
\[
 \mathcal U_k^{\,n}=
 \frac{2ac}{1+ac}\frac{1+\delta_k^{\,n}/2}{\delta_k^{\,n}},
 \qquad
 \mathcal V_k^{\,n}=
 \frac{2ac}{1-ac}\frac{1-\delta_k^{\,n}/2}{\delta_k^{\,n}}.
\]
They satisfy
\(\mathcal U_k^{\,n}\mathcal V_k^{\,n}=P(\delta_k^{\,n})\).
Choose one nonzero value of \(u\) at a reference site and define
\begin{equation}
 u_{k+1}^{\,n}
 =\frac{\mathcal U_k^{\,n}}{\rho_k^{\,n}}u_k^{\,n},
 \qquad
 u_k^{\,n+1}=E_k^{\,n}e^{bw_k^{\,n}}u_k^{\,n},
 \qquad
 v_k^{\,n}=\frac{\rho_k^{\,n}}{u_k^{\,n}}.
 \label{eq:Cayley-uv-reconstruction}
\end{equation}
These two recurrences for \(u\) are compatible.  Computing
\(u_{k+1}^{\,n+1}\) in the two possible orders gives
\(E_{k+1}^{\,n}e^{bw_{k+1}^{\,n}}\mathcal U_k^{\,n}u_k^{\,n}/\rho_k^{\,n}\)
and
\(e^{bw_k^{\,n}}\mathcal U_k^{\,n+1}u_k^{\,n}/(E_k^{\,n}\rho_k^{\,n})\),
which agree because \eqref{eq:Cayley-E-product-two-forms} gives
\[
 \frac{\mathcal U_k^{\,n+1}}{\mathcal U_k^{\,n}}
 =C_k^{\,n}e^{b(w_{k+1}^{\,n}-w_k^{\,n})}
 =E_k^{\,n}E_{k+1}^{\,n}
  e^{b(w_{k+1}^{\,n}-w_k^{\,n})}.
\]

The definitions now give, without any choice of square roots,
\begin{align*}
 u_{k+1}^{\,n}v_k^{\,n}&=\mathcal U_k^{\,n},&
 u_k^{\,n}v_{k+1}^{\,n}&=\mathcal V_k^{\,n},\\
 \frac{u_k^{\,n+1}}{u_k^{\,n}}
 &=E_k^{\,n}e^{bw_k^{\,n}},&
 \frac{v_k^{\,n+1}}{v_k^{\,n}}
 &=E_k^{\,n}e^{-bw_k^{\,n}}.
\end{align*}
The first line recovers the spatial equation
\eqref{eq:Cayley-nonlinear-spatial}.  It also gives
\(u_{k+1}^{\,n}v_k^{\,n}/(u_k^{\,n}v_{k+1}^{\,n})
=\mathcal U_k^{\,n}/\mathcal V_k^{\,n}\), so by \eqref{eq:Cayley-phi-delta}
the reconstructed variables reproduce the given mesh intervals.  The
second line gives \(\phi_k^{\,n+1}/\phi_k^{\,n}=e^{2bw_k^{\,n}}\) with
\(\phi=u/v\).  On each connected segment at fixed \(k\), choose a
logarithm \(\ell_k^{\,n_*}\) of \(\phi_k^{\,n_*}\) at one site and extend
it in both directions by
\[
 \ell_k^{\,n+1}=\ell_k^{\,n}+2bw_k^{\,n}.
\]
The relation \(\phi_k^{\,n+1}/\phi_k^{\,n}=e^{2bw_k^{\,n}}\) ensures that \(e^{\ell_k^{\,n}}=\phi_k^{\,n}\)
throughout the segment.  With these choices of logarithms,
\eqref{eq:Cayley-physical-variables} recovers the given \(w\) exactly.
Reversing the calculation in
step~2, the first quadratic in \eqref{eq:Cayley-two-quadratics} gives
\(L_k^{\,n}M_k^{\,n}=\mu_0\), that is,
\eqref{eq:Cayley-nonlinear-uv}.  The second gives the same relation on the
neighbouring cell.  Since \(\mu_0\neq0\), both factors are
nonzero.  Defining \(\Gamma_k^{\,n}=L_k^{\,n}/\mu_0=1/M_k^{\,n}\)
then recovers \eqref{eq:Cayley-quotient-1} and
\eqref{eq:Cayley-quotient-2}.  This reconstructs the quotient system locally.
Conversely, every quotient solution with these \(\delta\), \(w\) and
\(E\) satisfies \eqref{eq:Cayley-rho-reconstruction} and
\eqref{eq:Cayley-uv-reconstruction} by \eqref{eq:Cayley-E},
\eqref{eq:Cayley-rho-delta} and \eqref{eq:Cayley-spatial-products}, so
the reconstruction is unique up to the choice of the two reference
values.
\end{proof}

\section{Proof of the time-continuum limit}
\label{app:limits}

\begin{proof}[Proof of proposition~\ref{prop:Cayley-local-limit}]
We first take the limit of the mesh equation.  We then expand the common
root through order \(b\), expand the first quadratic equation through order
\(b^2\), and eliminate the resulting auxiliary quantity.

\noindent\emph{Step 1. Mesh equation.}
The assumptions on \(\rho\) imply that the limiting mesh intervals also
satisfy \(\delta_k(T)\neq0,\pm2\).  Indeed,
\eqref{eq:Cayley-rho-reconstruction} gives
\(P(\delta_k^{\,n})=\rho_{k+1}^{\,n}\rho_k^{\,n}\), whose right-hand side
has a finite nonzero limit.  Since \(ac(1-a^2c^2)\neq0\), the function
\(P\) in \eqref{eq:Cayley-rho-delta} has a pole at zero and vanishes at
\(\pm2\), excluding all three values for the limit.
By the smoothness assumptions of the proposition, we may write
\[
 \delta_k^{\,n}=\delta_k+b \eta_k+O(b^2),\qquad
 \delta_k^{\,n+1}=\delta_k+b \eta_k+2b\dot\delta_k+O(b^2),
 \qquad
 w_k^{\,n}=w_k+O(b),
\]
where \(\dot\delta_k=\partial_T\delta_k\).  The term \(\eta_k\) is retained because a general smooth family may
contain an \(O(b)\) correction.  It cancels in the mesh equation below
and in the quadratic equation of step~3.  The possible \(O(b)\) correction in
\(w_k^{\,n}\) affects that equation only at order \(b^3\).
Let
\[
 H(\delta)=\log\frac{1+\delta/2}{1-\delta/2}.
\]
Choose the branch of the logarithm of the ratio in
\eqref{eq:Cayley-local-mesh} that tends to zero as \(b\to0\).  The mesh
equation \eqref{eq:Cayley-local-mesh} then gives
\[
 2b\,(w_{k+1}^{\,n}-w_k^{\,n})
 =H(\delta_k^{\,n+1})-H(\delta_k^{\,n})
 =2bH'(\delta_k)\,\dot\delta_k+O(b^2),
\]
where the terms \(b\eta_k\) cancel in the difference.  Since
\[
 H'(\delta)=\frac{1}{1-\delta^2/4},
\]
dividing by \(2b\) and letting \(b\to0\) gives
\begin{equation}
 \dot\delta_k=
 \left(1-\frac{\delta_k^2}{4}\right)(w_{k+1}-w_k),
 \label{eq:Cayley-limit-mesh-detail}
\end{equation}
which is \eqref{eq:intro-semidiscrete-mesh}.

\medskip
\noindent\emph{Step 2. First-order relation for the auxiliary variable.}
We next expand the common root.  Choose a local logarithm of \(\rho\)
that varies continuously with \(b\).  Since
\((E_k^{\,n})^2=\rho_k^{\,n+1}/\rho_k^{\,n}\) and \(E_k^{\,n}\to1\), we have
\(E_k^{\,n}=\exp\{\frac12(\log\rho_k^{\,n+1}-\log\rho_k^{\,n})\}\) for all
sufficiently small \(b\), and
\[
 \log\rho_k^{\,n+1}-\log\rho_k^{\,n}
 =2b\,\partial_T\log\rho_k+O(b^2).
\]
Hence
\begin{equation}
 E_k^{\,n}=1+b\sigma_k+O(b^2),
 \qquad \sigma_k=\partial_T\log\rho_k.
 \label{eq:Cayley-E-limit-expansion}
\end{equation}
Taking the limit in \eqref{eq:Cayley-rho-reconstruction} gives
\(\rho_{k+1}\rho_k=P(\delta_k)\).  Differentiating this relation and
dividing by its nonzero value yields
\[
 \sigma_{k+1}+\sigma_k
 =\frac{P'(\delta_k)}{P(\delta_k)}\dot\delta_k
 =-\frac{2\dot\delta_k}{\delta_k(1-\delta_k^2/4)}.
\]
The mesh equation \eqref{eq:Cayley-limit-mesh-detail} therefore gives
\begin{equation}
 \sigma_{k+1}+\sigma_k
 =-2\,\frac{w_{k+1}-w_k}{\delta_k}.
 \label{eq:Cayley-limit-sum}
\end{equation}

\medskip
\noindent\emph{Step 3. Difference relation from the first quadratic.}
We expand the first equation of \eqref{eq:Cayley-two-quadratics} at
each site, retaining the common root \(E_k^{\,n}\).  Put
\[
 \Sigma=1-a^2c^2,\qquad \mathcal K=\frac{4a^2c}{\Sigma}.
\]
Using the expansions from step~1 in the definition
\eqref{eq:Cayley-F} gives
\begin{equation}
 F_k^{\,n}(\delta_k^{\,n})
 =
 \frac{b\mathcal K}{\delta_k}
 -b^2\left\{
 \frac{\mathcal K \eta_k}{\delta_k^2}
 +\frac{a^2}{\Sigma}(2cw_k+1)\right\}
 +O(b^3),
 \label{eq:Cayley-F-limit-expansion}
\end{equation}
and
\begin{equation}
 F_k^{\,n}(-\delta_k^{\,n+1})
 =
 -\frac{b\mathcal K}{\delta_k}
 +b^2\left\{
 \frac{\mathcal K(\eta_k+2\dot\delta_k)}{\delta_k^2}
 -\frac{a^2}{\Sigma}(2cw_k+1)\right\}
 +O(b^3).
 \label{eq:Cayley-F-shifted-limit-expansion}
\end{equation}
Moreover,
\begin{equation}
 \Lambda
 =
 -\frac{2a^2(1+a^2c^2)}{\Sigma^2}b^2
 +O(b^4).
 \label{eq:Cayley-lambda-limit-expansion}
\end{equation}
When \eqref{eq:Cayley-E-limit-expansion} and
\eqref{eq:Cayley-F-limit-expansion}--\eqref{eq:Cayley-lambda-limit-expansion}
are substituted into the first quadratic in
\eqref{eq:Cayley-two-quadratics}, the terms of order \(b\) cancel.  The
derivative of the left-hand side with respect to \(E\) is
\(2F_k^{\,n}(\delta_k^{\,n})E+\Lambda
-F_k^{\,n}(\delta_k^{\,n})F_k^{\,n}(-\delta_k^{\,n+1})=O(b)\), so the
\(O(b^2)\) term of \(E_k^{\,n}\) contributes only at order \(b^3\).
The terms containing \(\eta_k\) also cancel, and the coefficient of \(b^2\) is
\[
 \frac{2\mathcal K\sigma_k}{\delta_k}
 +\frac{2\mathcal K\dot\delta_k}{\delta_k^2}
 -\frac{2a^2}{\Sigma}(2cw_k+1)
 -\frac{2a^2(1+a^2c^2)}{\Sigma^2}
 +\frac{\mathcal K^2}{\delta_k^2}.
\]
Dividing by \(2\mathcal K\) and using the definition of \(Q_k\) in
\eqref{eq:intro-semidiscrete-operators} yields
\begin{equation}
 \frac{\sigma_k}{\delta_k}
 +\frac{\dot\delta_k}{\delta_k^2}
 -\frac{w_k}{2}
 -\frac{Q_k}{2}=0.
 \label{eq:Cayley-limit-intermediate}
\end{equation}
Substitution of \eqref{eq:Cayley-limit-mesh-detail} into
\eqref{eq:Cayley-limit-intermediate} gives
\[
 \frac{\sigma_k}{\delta_k}
 +\frac{w_{k+1}-w_k}{\delta_k^2}
 -\frac{w_{k+1}+w_k}{4}
 -\frac{Q_k}{2}=0.
\]
Using the sum relation \eqref{eq:Cayley-limit-sum} and multiplying by
\(-2\), we obtain
\begin{equation}
 \frac{\sigma_{k+1}-\sigma_k}{\delta_k}
 +\frac{w_{k+1}+w_k}{2}
 +Q_k=0.
 \label{eq:Cayley-limit-difference}
\end{equation}

The relation \eqref{eq:Cayley-limit-difference} holds at every site.
Replacing \(k\) by \(k-1\) gives
\begin{equation}
 \frac{\sigma_k-\sigma_{k-1}}{\delta_{k-1}}
 +\frac{w_k+w_{k-1}}{2}
 +Q_{k-1}=0.
 \label{eq:Cayley-limit-difference-left}
\end{equation}

\medskip
\noindent\emph{Step 4. Elimination of \(\sigma_k\).}
Finally, add \eqref{eq:Cayley-limit-difference} multiplied by
\(\delta_k\) and \eqref{eq:Cayley-limit-difference-left} multiplied
by \(\delta_{k-1}\).  In the notation
\eqref{eq:intro-semidiscrete-operators}, this gives
\[
 \sigma_{k+1}-\sigma_{k-1}
 =
 -\delta_k\bigl((Mw)_k+Q_k\bigr)
 -\delta_{k-1}\bigl((Mw)_{k-1}+Q_{k-1}\bigr).
\]
On the other hand, subtracting
\eqref{eq:Cayley-limit-sum} at \(k-1\) from
\eqref{eq:Cayley-limit-sum} at \(k\) gives
\[
 \sigma_{k+1}-\sigma_{k-1}
 =
 -2(\Delta w)_k+2(\Delta w)_{k-1}.
\]
Eliminating \(\sigma_{k+1}-\sigma_{k-1}\) between the last two equations
gives \eqref{eq:intro-semidiscrete-momentum}.  Together with
\eqref{eq:Cayley-limit-mesh-detail}, this shows that \(\delta_k(T)\) and
\(w_k(T)\) satisfy
\eqref{eq:intro-semidiscrete-momentum}--\eqref{eq:intro-semidiscrete-mesh}.
\end{proof}

\end{document}